\documentclass[aps,prl,twocolumn,superscriptaddress,nofootinbib,preprintnumbers]{revtex4-2}
\usepackage{amsmath,amssymb,graphicx,bm}
\newcommand{\Msun}{M_\odot}

\begin{document}

\title{
Can Self-Interacting Dark Matter Spikes Solve the Final Parsec Problem?}

\preprint{APCTP Pre2026-020}

\author{Donghui Jeong}
\affiliation{Department of Astronomy and Astrophysics and Institute for Gravitation and the Cosmos, The Pennsylvania State University, University Park, Pennsylvania 16802, USA}
\affiliation{School of Physics, Korea Institute for Advanced Study, Seoul 02455, Republic of Korea}
\author{Juhan Kim}
\email{kjhan@kias.re.kr (corresponding author)}
\affiliation{Center for Advanced Computation, Korea Institute for Advanced Study, Seoul 02455, Republic of Korea}
\author{Jinn-Ouk Gong}
\affiliation{Department of Science Education, Ewha Womans University, Seoul 03760, Republic of Korea}
\affiliation{Asia Pacific Center for Theoretical Physics, Pohang 37673, Republic of Korea}
\author{Jeong-Gyu Kim}
\affiliation{Quantum Universe Center, Korea Institute for Advanced Study, Seoul 02455, Republic of Korea}
\author{Ho Seong Hwang}
\affiliation{Astronomy Program, Department of Physics and Astronomy, Seoul National University, Seoul 08826, Republic of Korea}
\affiliation{SNU Astronomy Research Center, Seoul National University, Seoul 08826, Republic of Korea}
\affiliation{Institute for Data Innovation in Science, Seoul National University, Seoul 08826, Republic of Korea}

\author{Hyun Min Lee}
\affiliation{Department of Physics, Chung-Ang University, Seoul 06974, Republic of Korea}
\author{Seong Chan Park}
\affiliation{School of Physics, Korea Institute for Advanced Study, Seoul 02455, Republic of Korea}
\affiliation{Department of Physics, Yonsei University, Seoul 03722, Republic of Korea}

\date{\today}

\begin{abstract}
A hard supermassive black hole binary stalls after emptying its stellar loss cone, but can shrink further by ejecting particles from a self-interacting dark matter spike. Each $e$-fold of hardening by three-body slingshots demands ejecting dark matter comparable to the binary mass. The spike must supply this mass per hardening time, but self-interactions replace only one spike mass per relaxation time. For example, in the hardening time predicted by Alonso-\'Alvarez et~al.\ [Phys.\ Rev.\ Lett.\ \textbf{133}, 021401 (2024)], they supply under $1\%$ of the binary mass, too little to solve the final parsec problem.
\end{abstract}

\maketitle

\paragraph{Introduction.}

The final parsec problem~\cite{Begelman1980,Milosavljevic2003} has long been regarded as a major obstacle to the merger of supermassive black hole (SMBH) binaries.
Gravitational-wave (GW) emission alone merges circular equal-mass binaries within a Hubble time only below a threshold separation, which rises from $0.05$ to $1$~pc for total masses of $10^8$ to $6\times10^9\Msun$~\cite{Peters1964}. In a spherical galaxy, a wider binary shrinks (hardens) by ejecting stars whose orbits pass close to it, but two-body relaxation refills these orbits (the loss cone) too slowly to sustain hardening.
The binary therefore stalls at separations near a parsec.
However, the GW background reported by pulsar timing arrays (PTAs) is consistent with a population of SMBH binaries~\cite{NANOGrav2023} and therefore suggests that many binaries actually cross the final parsec.
Alonso-\'Alvarez, Cline, and Dewar (ACD) proposed that binaries do so through dynamical friction (DF) against a surrounding density spike of dark matter (DM) with a self-interaction cross section $\sigma/m\sim1~{\rm cm^2\,g^{-1}}$~\cite{ACD2024}.

This mechanism requires the spike to survive. The collisionless DM spike that forms around a single black hole~\cite{GondoloSilk1999} is destroyed by a binary~\cite{Merritt2002,Sharpe2026Mergers,Scarcella2026}.
A hard binary, whose orbital speed exceeds typical particle speeds, ejects collisionless DM, and its hardening may stall once the surrounding density drops~\cite{MerrittMilosavljevic2002}.
The energy deposited through DF also depletes collisionless spikes in intermediate-mass-ratio inspirals~\cite{Kavanagh2020}.
Reference~\cite{Sharpe2026EMRI} found that extreme-mass-ratio inspirals deplete collisionless spikes irreversibly but suggested that spikes of self-interacting DM (SIDM) could be partly replenished. ACD argued that an SIDM spike survives if the halo's isothermal core can absorb the binary's orbital energy and self-interactions ``rethermalize and replenish the spike sufficiently fast''~\cite{ACD2024}.
ACD and later work used the resulting inspiral to interpret the PTA spectrum and constrain SIDM~\cite{ACD2024,TiruvaskarGordon2026}.

ACD assume that the spike retains its equilibrium density~\cite{ShapiroParaschalidis2014} and that Chandrasekhar's DF formula~\cite{Chandrasekhar1943} at that density describes the orbital energy loss of a hard binary. How much mass must pass through the loss cone for a binary to cross the final parsec or shorten its residence time in the PTA band? We estimate the maximum supply from the spike and core and follow the spike's phase-space distribution with Monte Carlo simulations.

\paragraph{Loss-cone supply.}
\begin{figure}[t]
\includegraphics[width=\columnwidth]{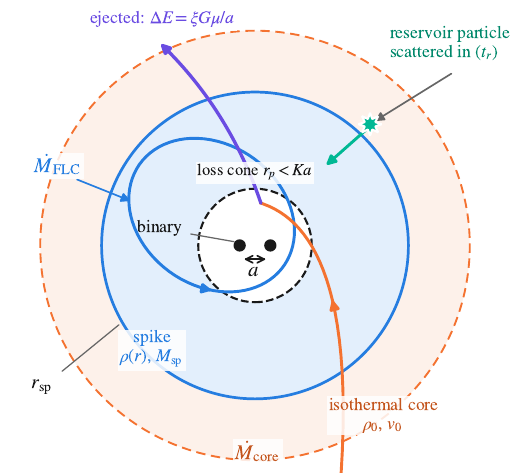}
\caption{Sketch of the binary, its loss cone, the SIDM spike (solid circle), and the isothermal core (outer dashed circle), not to scale.
Spike particles enter the loss cone (inner dashed circle) at rates up to $\dot M_{\rm FLC}$, core particles fall directly into it at rates up to $\dot M_{\rm core}$, and the binary ejects both, with a mean energy gain of $\xi G\mu/a$ per unit mass in each passage.
Self-interactions scatter reservoir particles, whose orbits reach beyond the spike, onto orbits inside it over the relaxation time $t_r$. Claude wrote the plotting code for Figs.~1 to 3 (see AI Use Disclosure).}
\label{fig:sketch}
\end{figure}

A binary of total mass $M_{\rm B}$, reduced mass $\mu$, and separation (semi-major axis) $a$ becomes hard below $a_h=G\mu/4v_0^2$, where $v_0$ is the one-dimensional velocity dispersion of the isothermal core.
For the ACD benchmark ($M_{\rm B}=6\times10^9\Msun$, mass ratio $q=1$, and $v_0=388$~km\,s$^{-1}$ in our reconstruction), $a_h\simeq11$~pc, and the binary is hard throughout ACD's DF inspiral from $10$ to $0.1$~pc.
A hard binary loses orbital energy, on average, to particles on loss-cone orbits~\cite{Quinlan1996}, defined by pericenters $r_p$ below a few times $a$ (Fig.~\ref{fig:sketch}).
We assume a mean energy gain of $\xi\,G\mu/a$ per unit mass in each loss-cone passage, as in a gravitational slingshot.
Energy conservation then gives
\begin{equation}
\frac{d\ln(1/a)}{dt}=2\xi\,\frac{\dot M_{\rm enc}}{M_{\rm B}},
\label{eq:hardening}
\end{equation}
where $\dot M_{\rm enc}$ is the DM mass that passes pericenter at $r_p<Ka$ per unit time and $K$ sets the loss-cone size.
The encounter rate $\dot M_{\rm enc}$ includes DM from both the spike and the core, which supply at most $\dot M_{\rm FLC}$ and $\dot M_{\rm core}$, respectively.

We choose $K=3$ and $\xi=0.5$ so that Eq.~\mbox{\eqref{eq:hardening}} reproduces the hardening rate measured in three-body scattering experiments~\mbox{\cite{Quinlan1996}}, and call this choice the standard prescription. In a Maxwellian background of density $\rho$ and one-dimensional dispersion $v$, Eq.~\mbox{\eqref{eq:hardening}} then gives $d(1/a)/dt=HG\rho/v$, with the dimensionless hardening rate $H=4\pi\sqrt{2/\pi}\,\xi K=15$. These experiments found $H\simeq14$ by following initially unbound particles until they escaped. When we integrate $1.2\times10^6$ test-particle orbits around a circular equal-mass binary~\mbox{\cite{SM}}, first pericenter passages alone yield $H=6$ to $8$. The standard prescription therefore transfers $1.9$ to $2.5$ times the measured energy per passage, which should accelerate the hardening.

We first assume instantaneous refilling of an isotropic equilibrium spike. Its full-loss-cone (FLC) supply rate is $\dot M_{\rm FLC}=\int dM(E)\,R_{\rm lc}(E)/P(E)$, where the fraction $R_{\rm lc}$ of the mass at energy $E$ reaches the binary once per orbital period $P$.
We approximate $\dot M_{\rm FLC}$ by a shell sum, adding $dM\,R_{\rm lc}/P$ over shells between $a$ and the spike radius $r_{\rm sp}=GM_{\rm B}/v_0^2$, the binary's influence radius, with $R_{\rm lc}=\min(1,2Ka/r)$ and $P=2\pi(r^3/GM_{\rm B})^{1/2}$.

\begin{figure*}[t]
\includegraphics[width=\textwidth]{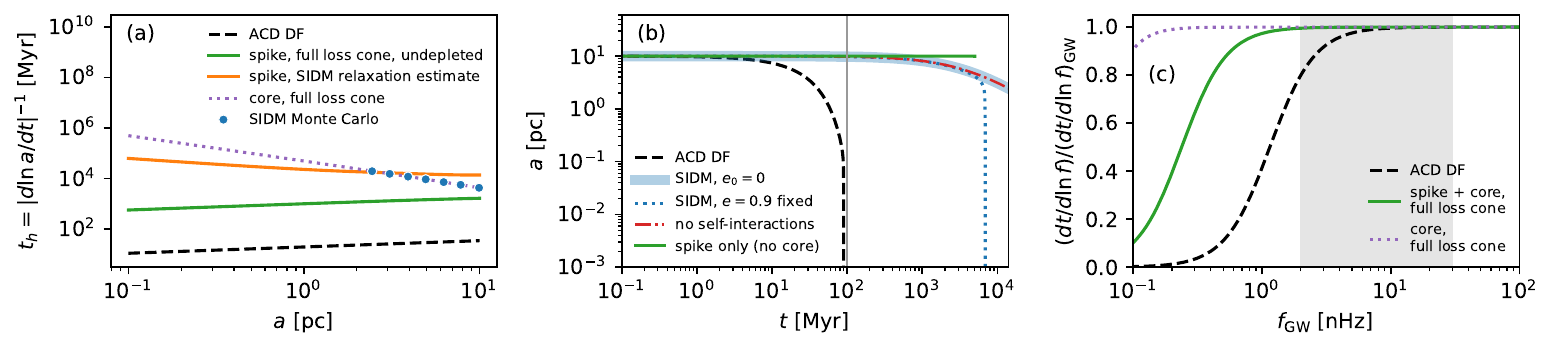}
\caption{Hardening of the ACD benchmark binary ($M_{\rm B}=6\times10^9\Msun$, $q=1$).
(a) Hardening time $t_h$ versus separation $a$.
Curves show the DF estimate~\mbox{\cite{ACD2024}}, the equilibrium spike with a permanently full loss cone, the same spike with its loss cone refilled by self-interactions [Eq.~\eqref{eq:criterion}, summed over shells~\cite{SM}], and core particles with a full loss cone.
Points show the SIDM Monte Carlo run with initial eccentricity $e_0=0$. (b) Separation for the DF estimate (dashed) and four Monte Carlo runs: SIDM with $e_0=0$, no self-interactions but the same core (overlapping the first), no core supply, and SIDM with $e$ fixed at $0.9$. The vertical line marks the core age $t_{\rm age}=0.1$~Gyr.
(c) Residence time $dt/d\ln f_{\rm GW}$ of the circular benchmark binary, divided by its value for pure GW inspiral, versus source-frame GW frequency $f_{\rm GW}$.
The gray shading marks the $2$ to $30$~nHz PTA band.}
\label{fig:evolution}
\end{figure*}

We apply this estimate to seven models whose cross sections lie in the range that ACD find viable for a core age of $t_{\rm age}=0.1$~Gyr (Table~\ref{tab:corners}). Three have $\sigma\propto v^{-n}$ with $n=2$, $3$, and $4$. The other four, including the benchmark, have a massive mediator, for which $\sigma$ is constant below a transition speed $v_t$ and falls as $v^{-4}$ above it.
Even in the full-loss-cone limit, the benchmark spike gives a hardening time $t_h=|d\ln a/dt|^{-1}$ that exceeds the DF estimate by a factor of $48$ to $52$ at every $a$ from $0.1$ to $10$~pc [Fig.~\ref{fig:evolution}(a)]. Steeper spikes give larger factors. For the spike $\rho\propto r^{-(3+n)/4}$ produced by $\sigma\propto v^{-n}$, the shell sum at $a\ll r_{\rm sp}$ gives a factor of $17$ for $n=2$ and $52$ for $n=4$, as in the inner benchmark spike~\cite{SM}.
Across the seven models, this factor ranges from $17$ to $56$ where the binary is hard.
The shell sum excludes the unstable orbits inside $a$, most of which the binary clears within a few periods.
Including them down to $0.01$~pc still leaves this factor between $5$ and $20$ in all models.

The DF estimate gives faster hardening partly because Chandrasekhar's formula with $\ln\Lambda\simeq3$ counts encounters at impact parameters above $a$.
Such encounters mainly perturb a hard binary's center of mass but barely change its orbital energy~\cite{Quinlan1996}.
The estimate also assumes an undisturbed spike, whereas in $N$-body simulations a binary with a mass ratio of $10^{-2}$ disrupts a collisionless spike, and the DF formula overestimates the DM-induced GW phase shift (dephasing) by about two orders of magnitude~\cite{Mukherjee2024,Banik2026}.

Without instantaneous refilling, the spike's mass limits the hardening, because each particle extracts limited energy before ejection. For $q=1$ and $\xi=0.5$, the mean gain $GM_{\rm B}/8a$ exceeds the binding energy per unit mass $GM_{\rm B}/2s$ for semi-major axis $s>4a$. Once our Monte Carlo runs clear the innermost orbits, the mean total gain before ejection, $\xi_{\rm tot}G\mu/a$, lies between $\xi G\mu/a$ and $G\mu/a$ even after repeated passages~\cite{SM}. Each $e$-fold of shrinkage therefore requires ejecting $JM_{\rm B}$, where $J=1/(2\xi_{\rm tot})\simeq0.5$ to $1$. The benchmark spike holds only $M_{\rm sp}=3.6\times10^6\Msun=6\times10^{-4}M_{\rm B}$ inside $r_{\rm sp}=172$~pc~\cite{SM}. It must be replenished about $10^3$ times per $e$-fold.

Self-interactions replenish the spike over the relaxation time $t_r=(\eta\rho v\,\sigma/m)^{-1}$, where $\eta=\sqrt{16/\pi}$ and $v$ is the local one-dimensional velocity dispersion~\cite{ShapiroParaschalidis2014}.
For $\sigma\propto v^{-n}$, the inner spike obeys $\rho\propto r^{-(3+n)/4}$ and $v\propto r^{-1/2}$.
Thus $t_r\propto r^{(5-n)/4}$, but the enclosed mass $M_{\rm sp}(<r)\propto r^{(9-n)/4}$ grows faster, and the relaxation supply $M_{\rm sp}(<r)/t_r(r)$ increases out to $r_{\rm sp}$ in all seven models.
In steady state, the spike therefore supplies the loss cone with at most about $M_{\rm sp}(<r_{\rm sp})/t_r(r_{\rm sp})$, and because each $e$-fold requires ejecting $JM_{\rm B}$, the hardening time obeys
\begin{equation}
t_h\gtrsim J\,\frac{M_{\rm B}}{M_{\rm sp}(<r_{\rm sp})}\,t_r(r_{\rm sp}).
\label{eq:criterion}
\end{equation}
For the benchmark and $J=1$, Eq.~\eqref{eq:criterion} gives $2.5\times10^4$~Myr, compared with $11$ to $34$~Myr from DF at $0.1$ to $10$~pc. Across the seven models, this estimate exceeds the longest DF time in this range by factors of $110$ ($n=2$) to $6300$~\cite{SM}.
For $t_{\rm age}=0.1$~Gyr, the seven models include the heaviest spike and the smallest of these factors in the range of cross sections that ACD find viable.
Even at $J=0.5$, the benchmark binary could not shrink tenfold within the age of the Universe, but the limit is as short as $1.1$~Gyr in the other models.
The Monte Carlo simulations below therefore decide whether the spikes suffice over a Hubble time.

If the spike alone shrinks the binary by a factor $F$ in time $T$, it must supply a mass $JM_{\rm B}\ln F$.
The initial spike and its replenishment supply at most about $M_{\rm sp}[1+T/t_r(r_{\rm sp})]$ when we neglect returns from the halo, so the spike must satisfy
\begin{equation}
\frac{M_{\rm sp}}{M_{\rm B}}\gtrsim\frac{J\ln F}{1+T/t_r(r_{\rm sp})}.
\label{eq:massrequirement}
\end{equation}
In all seven models, $t_r(r_{\rm sp})\simeq0.15\,t_{\rm age}$~\cite{SM}, so shrinking the binary tenfold ($F=10$) within $t_{\rm age}$ requires a spike of about $0.15$ to $0.30M_{\rm B}$.
The spikes in these models hold at most $7\times10^{-3}M_{\rm B}$.
They are this light because $r_{\rm sp}$ lies deep inside the core.
For a self-gravitating isothermal core of radius $r_c$, $M_{\rm sp}/M_{\rm B}=C(r_{\rm sp}/r_c)^2$, where $C$ depends on the spike profile (Sec.~S1~\cite{SM}).
The required mass corresponds to $r_{\rm sp}/r_c$ of $0.14$ to $0.27$, compared with $0.012$ in the benchmark.

ACD required the DF inspiral time to be at least the core relaxation time~\cite{ACD2024}. Equation~\eqref{eq:criterion} requires $t_r(r_{\rm sp})\lesssim(M_{\rm sp}/M_{\rm B})\,t_h/J$, only $6\times10^{-4}t_h$ in the benchmark for $J=1$. Reference~\cite{Daniel2026} estimated rapid replenishment for binaries close to merger, assigning each spike twice the black hole mass.

Core particles from beyond $r_{\rm sp}$ also fall directly into the loss cone.
A Maxwellian core of density $\rho_0$ and dispersion $v_0$ supplies at most
\begin{equation}
\dot M_{\rm core}=\pi(Ka)^2\rho_0\langle v\rangle+2\pi GM_{\rm B}Ka\,\rho_0\langle v^{-1}\rangle,
\label{eq:core}
\end{equation}
with $\langle v\rangle=\sqrt{8/\pi}\,v_0$ and $\langle v^{-1}\rangle=\sqrt{2/\pi}/v_0$.
For $Ka\ll r_{\rm sp}$, gravitational focusing dominates, and Eq.~\eqref{eq:hardening} gives $d(1/a)/dt\simeq HG\rho_0/v_0$, again far slower than the DF estimate [Fig.~\ref{fig:evolution}(a)].
Self-interactions enter the core supply only by setting $\rho_0$ and $v_0$.

\paragraph{Monte Carlo calculation.}
Between $0.1$~pc and $r_{\rm sp}$, the mean free path $\lambda=(\rho\,\sigma/m)^{-1}$ gives a Knudsen number $\lambda/r$ of $38$ to $2.7\times10^4$ across the seven models, placing the spike far from the hydrodynamic regime.
We therefore use an orbit-averaged Monte Carlo method~\cite{SM}, in which equal-mass simulated particles each represent an orbit in the Keplerian potential of $M_{\rm B}$ (the spike holds at most $7\times10^{-3}M_{\rm B}$).
The particles initially sample the isotropic distribution of the ACD spike on orbits with apocenters below $r_{\rm out}=r_{\rm sp}$, which form the simulated region.

DM on orbits with apocenters above $r_{\rm out}$ forms a reservoir, whose density we hold fixed at the ACD profile. We repeatedly place every simulated particle at a random position along its orbit, weighted by the time spent there, and let it scatter off a simulated or reservoir particle in the same radial bin. We approximate the scattering as isotropic, with the velocity-dependent momentum-transfer cross section of each model~\cite{SM}. We add a simulated particle whenever scattering lowers a reservoir particle's apocenter below $r_{\rm out}$.

On each pericenter passage with $r_p<Ka$, the standard prescription draws the particle's outgoing direction isotropically and its energy gain per unit mass from an exponential distribution of mean $\xi G\mu/a$, and the binary loses the energy that the particle gains. We remove ejected particles, add the loss-cone passages of reservoir particles as the core supply at the full-loss-cone rate of Eq.~\eqref{eq:core}, and include the GW-driven change in separation and eccentricity $e$~\cite{Peters1964}. Four tests validate the calculation~\mbox{\cite{SM}}.

\begin{figure}[t]
\includegraphics[width=\columnwidth]{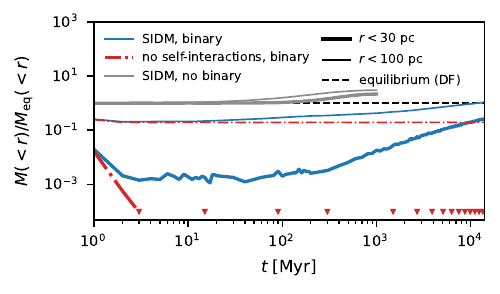}
\caption{Depletion of the benchmark spike.
Mass of simulated particles inside $r=30$~pc (thick) and $100$~pc (thin), divided by the initial equilibrium value, for SIDM with the binary (blue), the binary without self-interactions (red), and SIDM without a binary (gray, run to $1$~Gyr, with a slow drift~\mbox{\cite{SM}}).
Triangles mark times with no simulated particle inside $30$~pc, plotted at the one-particle level.
The DF estimate assumes the equilibrium value (dashed).
The mass inside $30$~pc rises at late times because the loss cone shrinks with $a$ and self-interactions slowly replenish the spike outside $Ka$.}
\label{fig:starvation}
\end{figure}

\paragraph{Results.}
Figure~\ref{fig:evolution}(b) shows the evolution of the benchmark, a massive-mediator model whose cross section is $\sigma_0/m=3$~cm$^2$\,g$^{-1}$ below the transition speed $v_t=500$~km\,s$^{-1}$ and falls as $v^{-4}$ above it. ACD set the DF inspiral time to the core age, $t_{\rm age}=0.1$~Gyr~\cite{ACD2024}. Starting at $a_0=10$~pc with the spike in equilibrium, the binary shrinks by $0.05\%$ in the first Myr, whereas the DF estimate predicts $3\%$. This equilibrium does not last. Inside $Ka_0=30$~pc, the spike initially holds $2.1\times10^5\Msun$, of which $1.8\times10^5\Msun$ is on simulated orbits. With the standard prescription, the binary removes $99.8\%$ of this simulated mass within $2$~Myr and, as with measured energy gains~\cite{SM}, keeps the region depleted afterward (Fig.~\ref{fig:starvation}).

Self-interactions restore the simulated mass inside $30$~pc to only $2\%$ of its equilibrium value after $1$~Gyr and $6\%$ after $3$~Gyr, whereas the DF estimate assumes the full equilibrium mass. Over the first $3$~Gyr, they scatter $9\times10^3\Msun$ per Myr from the reservoir into the benchmark's simulated region, only $4\%$ of the relaxation supply $M_{\rm sp}(<r_{\rm sp})/t_r(r_{\rm sp})$ that Eq.~\eqref{eq:criterion} allows.
Nearly all of this inflow is ejected or scattered back~\mbox{\cite{SM}}.
With the spike supply alone, the benchmark binary shrinks from $10$ to $9.97$~pc in $3$~Gyr, and by then the smallest separation among the seven models is $9.81$~pc~\cite{SM}.

The core supply dominates the hardening and brings the benchmark binary to $5.9$~pc at $3$~Gyr and $2.4$~pc at $14$~Gyr.
Integrating Eq.~\eqref{eq:hardening} with only the core supply of Eq.~\eqref{eq:core} and GW emission reproduces Table~\ref{tab:corners} to within $4\%$~\cite{SM}.
Switching off self-interactions at fixed core changes the benchmark separation by only $0.2\%$ at $3$~Gyr and $0.6\%$ at $14$~Gyr.
Both runs assume a full core loss cone, so this comparison does not test how self-interactions refill it.
The spike supplies less than $1\%$ of the mass that passes through the loss cone. Varying the particle number, time step, random seed, or $r_{\rm out}$ changes the $3$~Gyr separation by at most $0.05$~pc. Increasing $K$ to $5$ gives $4.5$~pc~\cite{SM}.

\begin{table}[t]
\caption{Monte Carlo results for the seven models, whose cross sections lie in the range that ACD find viable~\mbox{\cite{ACD2024}}, with $t_{\rm age}=0.1$~Gyr.
The model column gives the velocity dependence (transition speed $v_t$ in km\,s$^{-1}$ for a massive mediator, or exponent $n$ in $\sigma=\sigma_0(v/v_{\rm ref})^{-n}$ with $v_{\rm ref}=100$~km\,s$^{-1}$ for a power law) and $\sigma_0/m$ in cm$^2$\,g$^{-1}$.
The separations $a_{3}$ and $a_{14}$ are those at $t=3$ and $14$~Gyr for $e_0=0$, and $t_{\rm m}$ is the merger time with $e$ fixed at $0.9$.
For $\sigma_0/m=25$~cm$^2$\,g$^{-1}$, the binary is not hard at $a_0=10$~pc ($a_h\simeq3$~pc), and $H=15$ overestimates its early hardening.}
\label{tab:corners}
\begin{ruledtabular}
\begin{tabular}{lccc}
Model & $a_{3}$ [pc] & $a_{14}$ [pc] & $t_{\rm m}$ [Gyr]\\
\hline
massive, $v_t{=}500$, $3$ (ACD) & 5.91 & 2.44 & 6.9\\
massive, $v_t{=}300$, $2.5$ & 4.25 & 1.38 & 4.3\\
massive, $v_t{=}500$, $2.5$ & 4.68 & 1.60 & 4.9\\
massive, $v_t{=}500$, $25$ & 8.74 & 6.14 & $>14$\\
$n{=}2$, $45$ & 5.89 & 2.41 & 6.8\\
$n{=}3$, $200$ & 6.12 & 2.61 & 7.3\\
$n{=}4$, $500$ & 5.49 & 2.13 & 6.1\\
\end{tabular}
\end{ruledtabular}
\end{table}

Across the seven models, no circular binary reaches the GW threshold of $1$~pc within $14$~Gyr when ejected particles are removed.
Eccentric binaries can merge sooner because GW emission rises steeply with eccentricity.
Loss-cone passages can make an eccentric binary more eccentric~\cite{Quinlan1996,Sesana2006}, and we therefore run an illustrative case with $e$ fixed at $0.9$, which makes mergers faster because it ignores GW-driven circularization.
We again use the standard prescription, although it is calibrated for a circular binary.
At $e=0.9$, six of the seven binaries merge after $4.3$ to $7.3$~Gyr ($43$ to $73$ times $t_{\rm age}$).
The core supply and high-eccentricity GW emission drive these mergers, in which the spike supplies at most $3\%$ of the mass that passes through the loss cone.
Models with $t_{\rm age}=1$~Gyr and $\sigma_0$ ten times smaller have the same $\sigma_0t_{\rm age}$, which fixes the core, and the six binaries would merge only after $4$ to $7$ times $t_{\rm age}$.

\paragraph{Discussion.}
Our Monte Carlo calculation uses a generous DM supply, which should accelerate the hardening. It holds the reservoir density fixed, however much mass the reservoir supplies to the spike. It also keeps the loss cone full of core particles, which gives the maximum core supply at fixed $\rho_0$ and $v_0$. The loss cone does not stay full even in triaxial galaxies, where torques continually bring stars into it. Binaries in these galaxies can merge without two-body relaxation, but they harden substantially more slowly than with a full loss cone~\cite{Vasiliev2015}. Despite the generous supply in our calculation, none of the seven circular binaries reaches the GW threshold of $1$~pc within $14$~Gyr.

The calculation also removes ejected particles, which instead slows the hardening. Most remain bound to the halo and can return, as ejected stars do~\cite{Milosavljevic2003}. In a separate calculation that omits the spike, we follow ejected core particles through a static halo until they scatter~\mbox{\cite{SM}}. They change the separation at $t_{\rm age}=0.1$~Gyr by at most about $1\%$, but their effect accumulates. In an exactly spherical halo, where returning particles keep their pericenters, three of the seven circular binaries reach $1$~pc after $8.2$ to $13.2$~Gyr. In a potential flattened by $3\%$ to $10\%$, most returning particles miss the binary, and no circular binary reaches $1$~pc within $14$~Gyr. With $e$ fixed at $0.9$ and a spherical halo, returning particles let the same six binaries merge earlier, after $2.8$ to $6.3$~Gyr, or at least $28$ times $t_{\rm age}$~\cite{SM}.

Holding $\rho_0$ and $v_0$ fixed can either overestimate or underestimate the hardening rate. In our host halo, which contains no stars, the core would expand and heat up with age if we let it evolve. The lower $\rho_0$ and higher $v_0$ would reduce the core supply and slow the hardening~\mbox{\cite{SM}}. Fixing $\rho_0$ and $v_0$ therefore overestimates the hardening rate. In galaxies with lighter binaries ($M_{\rm B}\sim10^7$ to $10^8\Msun$), however, the core can lie inside the half-light radius, where stars typically dominate the mass~\mbox{\cite{Cappellari2013,Zhu2024}}. Their gravity makes an SIDM core smaller and denser~\mbox{\cite{Kaplinghat2014}} and hastens the contraction that follows the expansion~\mbox{\cite{Zhong2023}}. The core supply could then exceed Eq.~\mbox{\eqref{eq:core}} for constant $\rho_0$ and $v_0$, and fixing them would underestimate the hardening rate. Quantifying this effect requires evolving the core and the binary together.

We neglect two further effects. Number-changing self-interactions, such as $3\to2$ processes, can deplete the spike even more at high density~\mbox{\cite{Betancourt2025}}.
Stars can also harden the binary directly.
Near $10^9\Msun$ black holes, stellar densities exceed the benchmark DM core density $\rho_0\simeq0.1\Msun\,{\rm pc}^{-3}$ by orders of magnitude, and stellar loss-cone refilling may instead determine whether binaries merge~\mbox{\cite{Vasiliev2015}}.

For a population of circular binaries at a fixed merger rate, the characteristic strain $h_c$ measured by PTAs obeys $h_c^2\propto f_{\rm GW}^{4/3}\,dt/d\ln f_{\rm GW}$, where $dt/d\ln f_{\rm GW}$ is the residence time.
By shortening this time, environmental hardening reduces $h_c$ unless $t_h$ is much longer than the GW inspiral time.
Figure~\ref{fig:evolution}(c) shows the ratio of the residence time of the circular benchmark binary at zero redshift to that of pure GW inspiral, assuming the binary reaches each frequency.
In the DF estimate, this ratio is $41\%$ ($80\%$) at $f_{\rm GW}=1$ ($2$)~nHz, producing the low-frequency turnover that ACD used to fit the PTA spectrum~\cite{ACD2024}.
By contrast, even with full loss cones, the benchmark's equilibrium spike and core together produce no turnover at $f_{\rm GW}\ge1$~nHz, where this ratio stays above $97\%$ ($92\%$ including spike orbits inside $a$).
Once the binary has emptied the spike, the core supplies nearly all the DM encounters. GW emission overtakes core hardening at $f_{\rm GW}\simeq0.05$~nHz in the benchmark and $0.03$ to $0.06$~nHz across the seven models, far below the frequencies that PTAs measure~\cite{SM}.

Reproducing the DF residence times in Fig.~\ref{fig:evolution}(c) between $2$ and $4$~nHz with $\xi=0.5$ would require about $80M_{\rm sp}$ to pass through the loss cone, counting repeat passages (Sec.~S7~\cite{SM}).

To conclude, SIDM spikes can solve the final parsec problem only if they supply DM comparable to the binary mass within each hardening time.
Because self-interactions replace at most about one spike mass per relaxation time, this requires $M_{\rm sp}/M_{\rm B}\gtrsim J\,t_r(r_{\rm sp})/t_h$.
At $J=1$, the spikes in the seven models fall short of this condition by factors of $110$ to $6300$, depending on the model, even for the longest DF hardening time between $10$ and $0.1$~pc.
Meeting the condition is not enough.
In the benchmark run, self-interactions deliver only $4\%$ of this maximum supply, and the spike alone shrinks none of the seven binaries from $10$~pc to below $9.81$~pc in $3$~Gyr.
Some binaries in the seven models do merge within $14$~Gyr, but the core supply and GW emission drive these mergers, not the spike.
For a full core loss cone and $Ka\ll r_{\rm sp}$, the ratio $\rho_0/v_0$ thus sets the DM hardening rate at fixed $H$.
PTA constraints on SIDM that assume a sustained equilibrium spike should therefore be reassessed~\mbox{\cite{ACD2024,TiruvaskarGordon2026}}.

\begin{acknowledgments}
\paragraph{Acknowledgments.}
J.K. is supported by KIAS Individual Grant KG039605 at the Korea Institute for Advanced Study.
D.J. was supported by NSF grant AST-2407298 at PSU, as well as by a KIAS Individual Grant, PG088301.
H.S.H. acknowledges support from the National Research Foundation of Korea (NRF) funded by the Korea government (MSIT; RS-2026-25482692) and the Global-LAMP Program funded by the Ministry of Education (RS-2023-00301976). J.-G.K. acknowledges support from KIAS Individual Grant QP098702 at KIAS.
J.-O.G. is supported in part by the NRF Grant (RS-2024-00336507). J.-O.G. is further supported by the Ewha Womans University Research Grant of 2026 (1-2026-0486-001-1). J.-O.G. is grateful to the Asia Pacific Center for Theoretical Physics for hospitality while this work was in progress.
H.M.L. is supported in part by the Basic Science Research Program through the NRF funded by the Ministry of Education, Science and Technology (NRF-2022R1A2C2003567). S.C.P. was supported by National Research Foundation of Korea (NRF) grants
funded by the Korean government (MSIT), Nos.~(RS-2024-00340153) and (RS-2026-25607498).
\end{acknowledgments}

\paragraph{Data availability.}
The codes, input parameters, and simulation outputs that support the findings of this article are openly available~\mbox{\cite{Jeong2026Zenodo}}.

\paragraph{AI Use Disclosure.}
J.K. started this project and provided the idea of studying the final parsec problem with SIDM.
Claude (Anthropic; mainly Opus 5.5, Opus 5.6, and Fable 5.2) was used to plan the calculations, to write and run the codes that produced the results and figures, to check derivations, to survey the literature, and to draft and revise the text.
Codex (OpenAI; GPT-6 Luna) was used to write one of these codes, the solver for the isothermal core.
Codex (GPT-6 Astra) and Gemini 4 Carbon (Google) were used to review the calculations and drafts and to suggest edits.
Claude and Codex also helped to refine the research question.
The authors directed and reviewed this work, and two of them independently reproduced key results.
J.-O.G. obtained the separations and merger times of Table~\mbox{\ref{tab:corners}} to within $4\%$ analytically, from the core supply and GW emission alone. J.-G.K. obtained the benchmark separations at $3$~Gyr with a separate Monte Carlo code, also written with Claude~\cite{SM}.
The authors take full responsibility for the manuscript.

\paragraph{Conflict of interest.}
The authors declare no conflict of interest.

\end{document}


\title{Supplemental Material for ``Can Self-Interacting Dark Matter Spikes Solve the Final Parsec Problem?''}

\author{Donghui Jeong}
\author{Juhan Kim}
\author{Jinn-Ouk Gong}
\author{Jeong-Gyu Kim}
\author{Ho Seong Hwang}
\author{Hyun Min Lee}
\author{Seong Chan Park}
\maketitle

\section{S1.
Halo, spike, and cross-section models}
\begin{figure*}[p]
\includegraphics[width=0.98\textwidth]{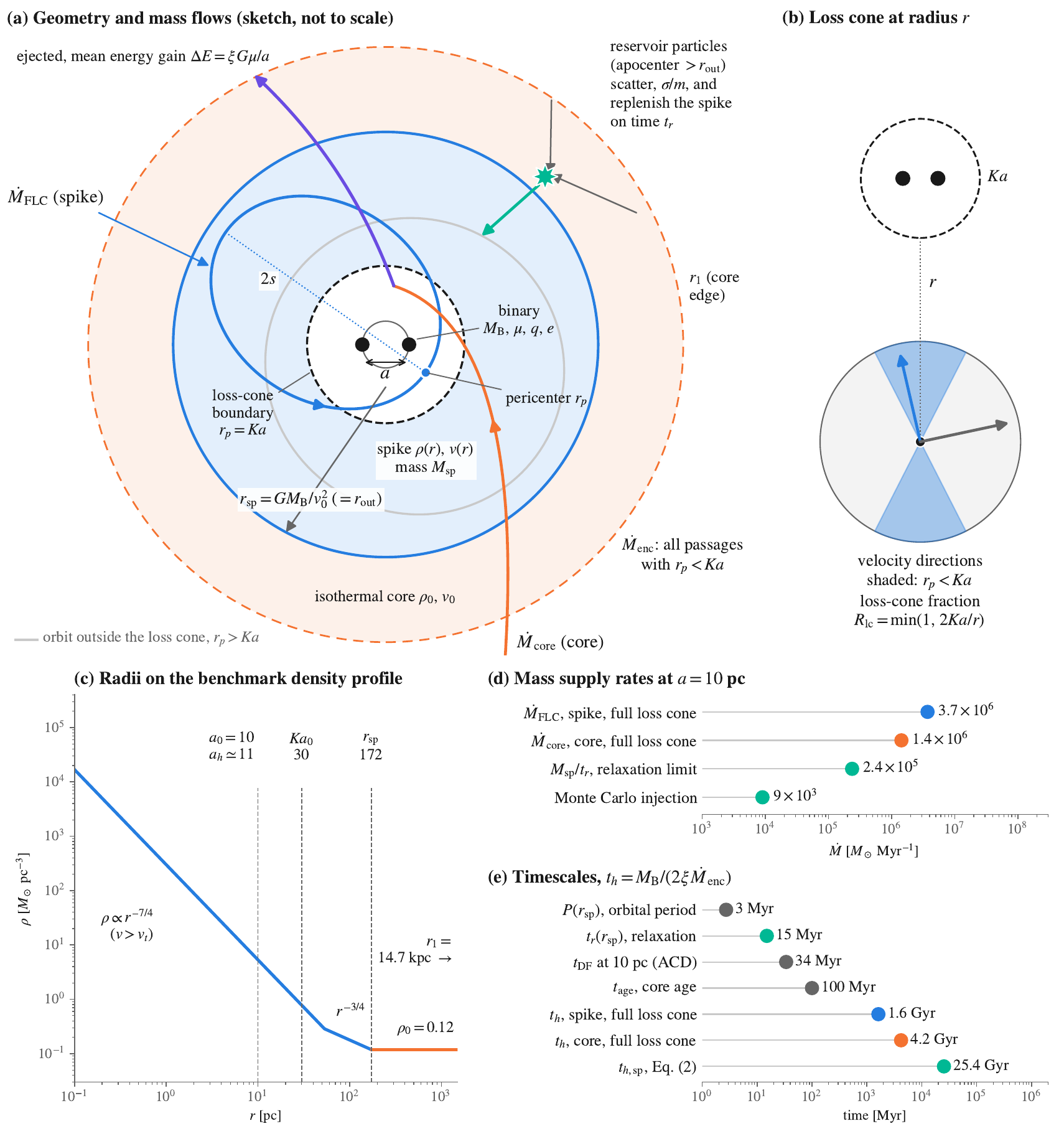}
\caption{Main symbols of the Letter, with values for the ACD benchmark ($M_{\rm B}=6\times10^9\Msun$, mass ratio $q=1$).
(a) Sketch of the binary inside the spike (blue) and the isothermal core (orange), not to scale.
The dotted line marks the major axis, of length $2s$, of a spike orbit. The mass rate $\dot M_{\rm enc}$ includes all passages with pericenter $r_p<Ka$, where $K$ sets the loss-cone size.
The spike supplies at most $\dot M_{\rm FLC}$ and the core at most $\dot M_{\rm core}$.
Self-interactions scatter particles from the reservoir (orbits with apocenters above $r_{\rm out}$) into the simulated region (orbits with apocenters below $r_{\rm out}$).
(b) Loss cone at radius $r$.
A particle whose velocity points in one of the shaded directions has $r_p<Ka$.
(c) Equilibrium density profile, whose slope changes where $v(r)=v_t$, and characteristic radii in pc.
Here $a_0$ is the initial separation of the binary in the Monte Carlo calculation, and the binary is hard below $a_h=G\mu/4v_0^2$, where $\mu$ is its reduced mass.
(d) Mass supply rates at $a=10$~pc.
The Monte Carlo injection rate is the mass scattered per unit time from the reservoir into the simulated region, averaged over the first $3$~Gyr.
(e) Timescales of the benchmark, with the hardening times evaluated at $a=10$~pc.
The label Eq.~(2) refers to the Letter, and $t_{h,{\rm sp}}$ and $t_{\rm DF}$ are defined in Table~\ref{tab:models}. Claude wrote the plotting code for this figure (see the AI Use Disclosure of the Letter).}
\label{fig:notation}
\end{figure*}

Figure~\ref{fig:notation} illustrates the main symbols of the Letter.
We construct the host halo and the self-interacting dark matter (SIDM) spike following Alonso-\'Alvarez, Cline, and Dewar (ACD)~\cite{ACD2024}.
The outer halo follows the Navarro-Frenk-White profile of Ref.~\cite{ACD2024} with $\rho_s=3\times10^{-4}\Msun\,{\rm pc}^{-3}$ and $r_s=2$~Mpc.
At the matching radius $r_1$, this profile joins an isothermal core of central density $\rho_0$ and one-dimensional velocity dispersion $v_0$. The core is a solution of the Poisson equation for a self-gravitating isothermal sphere, and three conditions fix $r_1$, $\rho_0$, and $v_0$. The first is that a particle at $r_1$ scatters about once within the core age $t_{\rm age}$, the time over which self-interactions have shaped the core. Following Ref.~\cite{ACD2024}, we write this condition as $\rho(r_1)\,(\sigma/m)\,v_0\,t_{\rm age}=1$, where the self-interaction cross section $\sigma$ is evaluated at $v_0$ and $m$ is the mass of a dark matter particle. The other two, taken from Appendix~B of that reference, are that the density of the core at $r_1$ and its mass inside $r_1$ equal those of the Navarro-Frenk-White profile. ACD treat $t_{\rm age}$ as a free parameter, because it includes the unknown time that the binary takes to reach a separation of about $10$~pc.

For the self-gravitating isothermal sphere before the spike forms, we define the core radius $r_c\equiv3v_0/(4\pi G\rho_0)^{1/2}$. The matching radius $r_1$ is close to $r_c$ in these models because $r_1\ll r_s$. In this limit the outer halo has $\rho\propto r^{-1}$, so its mean density inside $r_1$ is $3\rho(r_1)/2$. Matching both the density and the enclosed mass requires the same ratio $\bar\rho(<r_1)/\rho(r_1)$ in the core. The regular solution of $v_0^2\nabla^2\ln\rho=-4\pi G\rho$ reaches this ratio at $r_1\simeq r_c$. The relation between the two radii thus depends on the outer profile and the matching conditions.

The seven models of the Letter share this outer halo and a core age of $t_{\rm age}=0.1$~Gyr, and they differ only in the cross section. Three of them adopt a power law, $\sigma(v)=\sigma_0(v/v_{\rm ref})^{-n}$ with $n=2$, $3$, or $4$ and $v_{\rm ref}=100$~km\,s$^{-1}$. The other four are massive-mediator models, in which a massive particle, such as a dark photon, carries the force between dark matter particles. The momentum-transfer cross section is then nearly constant at low speeds and falls as $v^{-4}$ at high speeds~\cite{ACD2024}. For these models, we adopt $\sigma=\sigma_0$ for $v\le v_t$ and $\sigma=\sigma_0(v_t/v)^4$ for $v>v_t$, where $v_t$ is the transition speed. This cross section corresponds to $n=0$ below $v_t$ and to $n=4$ above it. The ACD benchmark is the massive-mediator model with $v_t=500$~km\,s$^{-1}$ and $\sigma_0/m=3$~cm$^2$\,g$^{-1}$.

Inside the spike radius $r_{\rm sp}=GM_{\rm B}/v_0^2$, the influence radius of the binary of total mass $M_{\rm B}$, a cross section $\sigma\propto v^{-n}$ produces a spike whose density equals $\rho_0$ at $r_{\rm sp}$ and rises inward as $\rho\propto r^{-(3+n)/4}$, as derived below. Following Refs.~\cite{ACD2024,ShapiroParaschalidis2014}, we evaluate $\sigma$ in this profile at the local one-dimensional velocity dispersion $v(r)$. In the massive-mediator models, the spike therefore follows $\rho\propto r^{-7/4}$ where $v(r)>v_t$ and breaks to $\rho\propto r^{-3/4}$ where $v(r)<v_t$. In two of these four models, the one with $v_t=300$~km\,s$^{-1}$ and the one with $\sigma_0/m=25$~cm$^2$\,g$^{-1}$, $v_0$ exceeds $v_t$, and the spike follows $\rho\propto r^{-7/4}$ throughout. For the velocity dispersion inside the spike, we use $v(r)=v_0[\tfrac{4}{11}(r_{\rm sp}/r)^{1/2}+\tfrac{7}{11}]$, which is Eq.~(B6) of Ref.~\cite{ACD2024}. ACD obtained this expression by modifying the approximation of Ref.~\cite{ShapiroParaschalidis2014} to keep $v$ continuous at $r_{\rm sp}$. We apply it as an approximation for every $n$ and on both sides of the $v_t$ break.

Let $M_{\rm sp}=\int_0^{r_{\rm sp}}4\pi r^2\rho\,dr$ and $\bar\rho_{\rm sp}=3M_{\rm sp}/(4\pi r_{\rm sp}^3)$. Substituting $M_{\rm B}=v_0^2r_{\rm sp}/G$ and the definition of $r_c$ gives
\begin{equation}
\frac{M_{\rm sp}}{M_{\rm B}}=C\left(\frac{r_{\rm sp}}{r_c}\right)^2,
\qquad C=3\frac{\bar\rho_{\rm sp}}{\rho_0}.
\label{eq:spikefraction}
\end{equation}
The quadratic scaling holds for any fixed spike profile in units of $\rho_0$ and $r_{\rm sp}$. For $\rho=\rho_0(r_{\rm sp}/r)^\gamma$ with $\gamma<3$, $C=9/(3-\gamma)$. For a continuous broken power law with inner slope $7/4$ and outer slope $3/4$, integrating on either side of the break at $r_t$ gives $C=4+(16/5)(r_t/r_{\rm sp})^{9/4}$. Across the seven models, $C$ ranges from $4$ to $7.2$. In the benchmark, $r_{\rm sp}/r_c=0.012$ and $M_{\rm sp}\simeq6\times10^{-4}M_{\rm B}$. The statement of ACD that the spike mass is typically comparable to that of the black hole~\mbox{\cite{ACD2024}} thus does not apply to these models, whose spikes hold at most $7\times10^{-3}M_{\rm B}$ (Table~\mbox{\ref{tab:models}}). For comparison, Eq.~(1) of the Letter requires the benchmark binary to eject up to $M_{\rm B}\ln(100)/(2\xi)\simeq5M_{\rm B}$ on its way from $10$ to $0.1$~pc. This mass of $3\times10^{10}\Msun$ is about the dark matter mass of the benchmark core inside $4$~kpc.

The relaxation time, the mean time between self-scatterings of a particle, is $t_r=(\eta\rho v\,\sigma/m)^{-1}$ with $\eta=\sqrt{16/\pi}$~\cite{ShapiroParaschalidis2014}. As in the density profile of the spike, we evaluate $\sigma$ at $v(r)$, whereas the Monte Carlo calculation uses the relative speed of each scattering pair (Sec.~S3). For a Maxwellian velocity distribution, the mean relative speed of two particles is $\eta v\simeq2.3v$. A cross section that falls with speed is smaller at this speed than at $v$, and evaluating $\sigma$ at $v$ therefore overestimates how fast the spike relaxes. With $\sigma$ evaluated at the relative speed of each pair, the mean squared change in the velocity of a particle per unit time is smaller by factors of $8$, $18$, and $32$ for $n=2$, $3$, and $4$ than with $\sigma$ evaluated at $v$. Our choice of $t_r$ thus overestimates how fast self-interactions can replenish the spike. Equation~(2) of the Letter uses the relaxation time at $r_{\rm sp}$, where the velocity dispersion is $v_0$ and the density is $\rho_0$. The scattering condition at $r_1$ therefore gives $t_r(r_{\rm sp})=t_{\rm age}\,\rho(r_1)/(\eta\rho_0)$. Because $\rho_0\simeq3\rho(r_1)$ in all seven models, this time is always close to $0.15\,t_{\rm age}$. Table~\ref{tab:models} summarizes the resulting core and spike quantities.

We now derive the density slope of the spike. Well inside $r_{\rm sp}$, the potential is Keplerian and $v\propto r^{-1/2}$. In steady state, self-interactions carry energy through the spike at a rate that does not depend on radius. This energy flux is of order the energy of the particles between $r$ and $2r$ divided by the relaxation time $t_r(r)$. Because the number of these particles scales as $\rho r^3$ and the energy of each as $v^2$, the flux condition is $\rho r^3v^2/t_r(r)={\rm const}$ [Ref.~\cite{ShapiroLightman1976} and Eq.~(18) of Ref.~\cite{ShapiroParaschalidis2014}].
For $\sigma\propto v^{-n}$, we obtain $t_r\propto(\rho v^{1-n})^{-1}$, and the flux condition becomes $\rho^2r^3v^{3-n}={\rm const}$, which gives $\rho\propto r^{-(3+n)/4}$.
The relaxation time then scales as $t_r\propto r^{(5-n)/4}$ and the enclosed spike mass as $M_{\rm sp}(<r)\propto r^{(9-n)/4}$.

These scalings lead to Eq.~(2) of the Letter, the approximate lower limit that relaxation sets on the hardening time $t_h$ when the spike alone supplies the loss cone. Relaxation renews the population of all spike orbits inside $r$ over a time of about $t_r(r)$ and therefore supplies mass to these orbits at a rate of at most about $M_{\rm sp}(<r)/t_r(r)$. In the power-law limit, this rate grows linearly with $r$ for every $n$. With the full expression for $v(r)$ and the $v_t$ break, it still increases monotonically with radius out to $r_{\rm sp}$ in all seven models, and its local slope $d\ln[M_{\rm sp}(<r)/t_r(r)]/d\ln r$ lies between $0.05$ and $1.3$ at all radii from $0.1$~pc to $r_{\rm sp}$. The rate is therefore largest at $r_{\rm sp}$. In steady state, the binary cannot remove particles faster than relaxation supplies them, which limits the ejected mass per unit time to $\dot M_{\rm ej}\lesssim M_{\rm sp}(<r_{\rm sp})/t_r(r_{\rm sp})$. The binary must eject $JM_{\rm B}$ per $e$-fold, where $J=1/(2\xi_{\rm tot})$ and $\xi_{\rm tot}G\mu/a$ is the mean total energy gain per unit mass before ejection. The hardening time is therefore $t_h=|d\ln a/dt|^{-1}=JM_{\rm B}/\dot M_{\rm ej}$, and inserting the limit on $\dot M_{\rm ej}$ yields Eq.~(2). All values of the right-hand side of Eq.~(2) that we quote are for $J=1$.

The limit on $\dot M_{\rm ej}$ is generous, because it assumes that every particle supplied to the spike orbits reaches the binary. In practice, only some of them do. In the benchmark run of the Letter, the binary ejects about half of the mass that scattering brings into the simulated region within $3$~Gyr, and further scattering returns most of the rest to reservoir orbits. If the particles change direction by many small deflections, their diffusion into an empty loss cone is slower than this limit by a factor of about $\ln R_{\rm lc}^{-1}$~\cite{Milosavljevic2003}, where $R_{\rm lc}$ is the loss-cone fraction shown in Fig.~\ref{fig:notation}(b). If each scattering event instead gives a particle a random direction, as in our Monte Carlo calculation, the event places the particle in the loss cone with a probability of only about $R_{\rm lc}$. We include neither reduction in Eq.~(2).

Figure~2(a) of the Letter also shows a version of this estimate that includes the logarithmic reduction and is summed over shells between $a$ and $r_{\rm sp}$. A shell of mass $dM$ and orbital period $P$ supplies the loss cone at its full-loss-cone rate $dM\,R_{\rm lc}/P$ or at its relaxation rate $dM/[t_r\max(1,\ln R_{\rm lc}^{-1})]$, whichever is smaller. For the benchmark, the resulting $t_h$ is comparable to the right-hand side of Eq.~(2). It is $0.5$ times this value at $a=10$~pc, because the sum holds the inner shells, where $t_r$ is shorter than at $r_{\rm sp}$, at their equilibrium mass, which relaxation could not sustain in steady state. At $a=0.1$~pc, it is $2.4$ times this value, because the logarithm and the full-loss-cone limit reduce the supply.

For $\xi=0.5$, Eq.~(1) of the Letter agrees with the estimate of Ref.~\cite{Quinlan1996} that a hard binary must interact with about its own mass in stars to shrink by a factor of $e$. In terms of the dimensionless mass ejection rate of that reference, $J=M_{\rm B}^{-1}dM_{\rm ej}/d\ln(1/a)$, Eq.~(1) corresponds to $J=1/(2\xi)$, or $J=1$ here, if the binary ejects every particle that crosses the loss cone. The reference measured lower values of $J$ for a circular equal-mass binary, because it counts as ejected only the stars that leave the binary faster than a threshold speed. These values lie between $0.1$ and $0.6$ for the velocity dispersion $v_0$ of the benchmark and separations of $10$ to $0.1$~pc.

For a binary that shrinks from $a_i$ to $a_i/F$ by ejecting spike particles, the required mass is $JM_{\rm B}\ln F$, with $J$ averaged over $\ln(1/a)$. After the innermost orbits clear, the mean total energy gain per unit mass before ejection is between $0.5G\mu/a$ and $G\mu/a$ (Sec.~S5), giving $J\simeq0.5$ to $1$ when we neglect returns from the halo. At fixed core and spike parameters, the initial spike and its replenishment supply at most about $M_{\rm sp}[1+T/t_r(r_{\rm sp})]$ in time $T$. Equation~\eqref{eq:spikefraction} then gives the estimated minimum
\begin{equation}
\frac{r_{\rm sp}}{r_c}\gtrsim
\left[\frac{J\ln F}{C[1+T/t_r(r_{\rm sp})]}\right]^{1/2}.
\label{eq:spikerequirement}
\end{equation}
With $F=10$, $T=t_{\rm age}$ and $t_r(r_{\rm sp})\simeq0.15\,t_{\rm age}$, the ranges of $J$ and $C$ give $0.14$ to $0.27$ for this minimum. This estimate assumes that all the available mass reaches the binary. It applies only to the spike contribution and excludes direct encounters with particles from the core.

Setting $J=1$ and omitting the initial spike mass in Eq.~\eqref{eq:spikerequirement} gives a necessary condition for self-scattering alone to supply the required mass
\begin{equation*}
Q_{\rm sp}(T)\equiv\frac{M_{\rm sp}}{M_{\rm B}}\frac{T}{t_r(r_{\rm sp})}\gtrsim\ln F.
\end{equation*}
For shrinkage from $10$ to $0.1$~pc, $\ln F=\ln 100\simeq4.6$. At $T=0.1$~Gyr, $Q_{\rm sp}$ falls short of this value by a factor of about $1200$ in the benchmark ($Q_{\rm sp}=0.0039$) and about $100$ even in the $v_t=300$~km\,s$^{-1}$ model, which has the largest $Q_{\rm sp}$ of the seven ($0.045$).

Equation~(3) of the Letter asks the spike alone to shrink the binary by the factor $F$. If core encounters and GW emission also contribute, the spike has to provide only a fraction $f_{\rm sp}$ of the total shrinkage $\ln F$, and the required mass falls to $JM_{\rm B}f_{\rm sp}\ln F$. The mass that the spike can supply then limits this fraction to
\begin{equation*}
f_{\rm sp}\lesssim\frac{1}{J\ln F}\,\frac{M_{\rm sp}}{M_{\rm B}}\left[1+\frac{T}{t_r(r_{\rm sp})}\right].
\end{equation*}
If the binary shrinks tenfold within $T=t_{\rm age}$, the spike can account for at most $5\%$ of the shrinkage in the $v_t=300$~km\,s$^{-1}$ model and $0.4\%$ in the benchmark, even for $J=0.5$. The other mechanisms must provide the rest.

The core depends steeply on $\rho_s$, which ACD quote to only one significant figure. Our benchmark core has $v_0=388$~km\,s$^{-1}$, whereas ACD quote $v_0\simeq500$~km\,s$^{-1}$ for a constant cross section with the same $\sigma_0/m$~\cite{ACD2024}. The two cores should agree, because $v_0<v_t$ and the benchmark cross section is constant below $v_t$. The rounding of $\rho_s$ can explain the difference, because a density of $\rho_s=3.4\times10^{-4}\Msun\,{\rm pc}^{-3}$, which rounds to theirs, gives $v_0=491$~km\,s$^{-1}$. We therefore repeat our main estimates for this density and for a lower one, $\rho_s=2.5\times10^{-4}\Msun\,{\rm pc}^{-3}$, which moves $v_0$ of the benchmark further from the value of ACD, to $273$~km\,s$^{-1}$.

The spike cannot drive the merger on the timescale of ACD's dynamical-friction (DF) estimate at any of these densities. At the higher density, the benchmark binary becomes hard at $a_h=6.7$~pc instead of $10.7$~pc, but even with a full loss cone, its spike gives a hardening time that is $52$ to $59$ times this DF estimate between $a=0.1$ and $10$~pc. At the lower density, this factor is still $31$ to $52$. The right-hand side of Eq.~(2) exceeds the longest DF estimate by factors of $140$ to $7200$ in the seven models at the higher density and by a factor of at least $38$ at the lower one. The time that the core supply needs to bring a binary to $1$~pc, however, depends on $\rho_s$. With only the core supply and gravitational-wave (GW) emission, all seven circular binaries remain wider than $1.2$~pc after $14$~Gyr at the higher density, whereas two of them, in the models with $v_t=300$~km\,s$^{-1}$ and with $v_t=500$~km\,s$^{-1}$ and $\sigma_0/m=2.5$~cm$^2$\,g$^{-1}$, reach $1$~pc after $12.1$~Gyr at the lower one. Monte Carlo runs at the lower density, which include the spike, bring these two binaries to $1$~pc after $10.8$ and $7.8$~Gyr, respectively. In these runs, the spike supplies $9\%$ and $31\%$ of the loss-cone flux until the binary reaches $1$~pc, and the second binary merges after $11.7$~Gyr. If ejected particles return in an exactly spherical halo (Sec.~S6), the $v_t=300$~km\,s$^{-1}$ binary reaches $1$~pc after about $7.3$~Gyr at the higher density and about $5.9$~Gyr at the lower one, instead of the $8.2$~Gyr that we find for $\rho_s=3\times10^{-4}\Msun\,{\rm pc}^{-3}$. The runs for these two densities inject $4$ instead of $40$ particles per Myr, which changes this time by only $1\%$ at the density of the Letter. All models of the Letter use this last density.

The core also changes as it ages. If we raise the core age in the construction above from $0.1$ to $1$~Gyr at a fixed cross section, $\rho_0$ falls and $v_0$ rises in all seven models, to $0.031\Msun\,{\rm pc}^{-3}$ and $739$~km\,s$^{-1}$ in the benchmark. Across the seven models, the core supply of Eq.~(4) of the Letter then falls to between $0.09$ and $0.38$ of its value at $0.1$~Gyr for separations of $1$ to $10$~pc ($0.14$ to $0.19$ in the benchmark). The models with $t_{\rm age}=1$~Gyr in the Letter keep the same core only because their $\sigma_0$ is ten times smaller. All runs of the Letter hold $\rho_0$ and $v_0$ at their values for $0.1$~Gyr, which therefore overestimates the hardening rate in this halo. The construction omits the gravity of stars, which can reverse this trend in galaxies with lighter binaries, as the Letter discusses.

\begin{table*}
\caption{Core and spike quantities for the seven models with $t_{\rm age}=0.1$~Gyr. As in Table~I of the Letter, the model column gives the transition speed $v_t$ in km\,s$^{-1}$ or the power-law exponent $n$, followed by $\sigma_0/m$ in cm$^2$\,g$^{-1}$.
Here $t_{h,{\rm sp}}$ is the right-hand side of Eq.~(2) of the Letter for $J=1$. The $t_{\rm DF}$ column gives the range of the dynamical-friction hardening time of Ref.~\cite{ACD2024} between $a=0.1$ and $10$~pc. For $n=3$, this time does not depend on $a$. The ratio column gives $t_{h,{\rm sp}}/\max t_{\rm DF}$, and the last column gives the range of the Knudsen number $\lambda/r$ between $0.1$~pc and $r_{\rm sp}$, where $\lambda$ is the mean free path.}
\label{tab:models}
\begin{ruledtabular}
{\footnotesize\begin{tabular}{lccccccccc}
Model & $v_0$ [km\,s$^{-1}$] & $\rho_0$ [$\Msun$\,pc$^{-3}$] & $r_{\rm sp}$ [pc] & $M_{\rm sp}$ [$\Msun$] & $t_r(r_{\rm sp})$ [Myr] & $t_{h,{\rm sp}}$ [Myr] & $t_{\rm DF}$ [Myr] & ratio & $\lambda/r$\\
\hline
massive, $v_t{=}500$, $3$ (ACD) & 388 & 0.119 & 172 & $3.6\times10^6$ & 15.0 & $2.5\times10^4$ & 10.7--33.8 & 750 & 78--$2.1\times10^4$\\
massive, $v_t{=}300$, $2.5$ & 305 & 0.193 & 277 & $4.1\times10^7$ & 15.1 & $2.2\times10^3$ & 0.88--2.8 & 790 & 38--$1.5\times10^4$\\
massive, $v_t{=}500$, $2.5$ & 326 & 0.169 & 243 & $1.4\times10^7$ & 15.1 & $6.6\times10^3$ & 7.7--24.5 & 270 & 47--$1.8\times10^4$\\
massive, $v_t{=}500$, $25$ & 714 & 0.033 & 51 & $4.3\times10^4$ & 14.5 & $2.0\times10^6$ & 100--317 & 6300 & 470--$2.7\times10^4$\\
$n{=}2$, $45$ & 387 & 0.119 & 172 & $4.3\times10^6$ & 15.0 & $2.1\times10^4$ & 61--193 & 110 & 78--$3.0\times10^3$\\
$n{=}3$, $200$ & 401 & 0.111 & 161 & $3.9\times10^6$ & 15.0 & $2.3\times10^4$ & 29.9 & 780 & 86--$7.6\times10^3$\\
$n{=}4$, $500$ & 365 & 0.134 & 194 & $9.8\times10^6$ & 15.0 & $9.2\times10^3$ & 2.4--7.5 & 1200 & 65--$1.7\times10^4$\\
\end{tabular}}
\end{ruledtabular}
\end{table*}

\section{S2.
Three-body scattering experiments}
To measure how a single pericenter passage changes the energy and the angular momentum of a particle, we integrate test-particle orbits in the field of a circular equal-mass binary (the restricted three-body problem).
Each particle starts on an incoming Keplerian orbit about the binary center of mass with a random orientation, a random binary phase, and a pericenter $r_p$ drawn uniformly between $0$ and $4a$.
We sample three families of incoming orbits, namely parabolic orbits, bound orbits with semi-major axis $s=5a$, and bound orbits with $s=20a$. The parabolic family represents particles that fall in from radii much larger than $a$, such as those from the core, and the bound families represent spike particles at two binding energies. The measured prescription of the Monte Carlo calculation draws its loss-cone passages from these integrations and selects the family according to the semi-major axis of the simulated particle (Sec.~S3). Parabolic orbits start at a radius of $20a$, whereas bound orbits start at the smaller of $20a$ and $0.98$ times the apocenter.

A second-order leapfrog (kick-drift-kick) integrator advances each orbit. In units with $G=M_{\rm B}=a=1$, in which the angular frequency of the binary is $\Omega=1$, the time step is $\Delta t=\varepsilon\min[d^{3/2},0.05\max(r,1)^{3/2}]$, where $\varepsilon$ is the time-step parameter, $d$ is the distance to the nearer black hole, and $r$ is the distance from the center of mass of the binary. In the potential of each black hole, we add $(10^{-5}a)^2$ to the squared distance so that the force stays finite when a particle comes very close.

A single passage begins at the starting radius and ends when the particle moves outward beyond $6.5a$ or, if it turns back earlier, when it reaches its first apocenter outside $2a$ after pericenter. If a particle is still bound to the binary after a passage, it can return, and the Monte Carlo calculation of Sec.~S3 treats each return as a new passage.
For each passage, we record the energy change $\Delta E$ per unit mass in units of $G\mu/a$, where $\mu$ is the reduced mass of the binary, and the final angular momentum $L$ per unit mass in units of $\sqrt{GM_{\rm B}a}$. We evaluate the energy at the start and at the end of the passage in the potential of the two black holes. Averaging $\Delta E$ over the passages at a given $x=r_p/a$ gives $g(x)$, the mean energy gain per passage in these units. All but four of the $1.2\times10^6$ orbits in the three largest ensembles (Table~\ref{tab:threebody}) complete their passage within the maximum integration time of $2000\,\Omega^{-1}$, about $320$ binary periods. We leave these four orbits out of all averages and out of the set of passages from which the measured prescription draws.

 Table~\ref{tab:threebody} summarizes ensembles of $4\times10^4$ orbits per family at $\varepsilon=0.01$ and $0.005$, together with $4\times10^5$ orbits per family at $\varepsilon=0.01$.
Although the mean energy gain is positive, $44\%$ to $47\%$ of the passages, depending on the family, reduce the energy of the particle. Two checks show that the integration errors are small. First, the exact dynamics conserves the Jacobi constant $E-\Omega L_z$, where $L_z$ is the angular momentum of the particle about the rotation axis of the binary. In our integrations, the mean absolute change in this constant over a passage ($\epsilon_J$ in the table) is at most $8\times10^{-6}G\mu/a$. Second, halving $\varepsilon$ changes the integral $\int g\,dx$ by less than $0.001$, well below its statistical uncertainty.

\begin{table}
\caption{Energy gain per passage from the three-body experiments.
For each orbital family, ensemble size $N$, and time-step parameter $\varepsilon$, we list the integral of $g(x)=\langle\Delta E\rangle/(G\mu/a)$ over $x=r_p/a$ from $0$ to $4$, the dimensionless hardening rate $H=4\pi\sqrt{2/\pi}\int g\,dx$, and the mean absolute Jacobi error $\epsilon_J$ in units of $G\mu/a$. The uncertainties in the integral are standard errors, computed from the scatter of $\Delta E$ within each bin of width $0.25$ in $x$.}
\label{tab:threebody}
\begin{ruledtabular}
\begin{tabular}{lccccc}
Family & $N$ & $\varepsilon$ & $\int g\,dx$ & $H$ & $\epsilon_J$\\
\hline
parabolic & $4\times10^4$ & 0.01 & $0.596\pm0.015$ & 6.0 & $5\times10^{-6}$\\
parabolic & $4\times10^4$ & 0.005 & $0.597\pm0.015$ & 6.0 & $4\times10^{-7}$\\
parabolic & $4\times10^5$ & 0.01 & $0.603\pm0.005$ & 6.0 & $5\times10^{-6}$\\
bound, $s=5a$ & $4\times10^4$ & 0.01 & $0.795\pm0.014$ & 8.0 & $8\times10^{-6}$\\
bound, $s=5a$ & $4\times10^4$ & 0.005 & $0.795\pm0.014$ & 8.0 & $1\times10^{-6}$\\
bound, $s=5a$ & $4\times10^5$ & 0.01 & $0.783\pm0.004$ & 7.8 & $7\times10^{-6}$\\
bound, $s=20a$ & $4\times10^4$ & 0.01 & $0.642\pm0.015$ & 6.4 & $7\times10^{-6}$\\
bound, $s=20a$ & $4\times10^4$ & 0.005 & $0.642\pm0.015$ & 6.4 & $8\times10^{-7}$\\
bound, $s=20a$ & $4\times10^5$ & 0.01 & $0.649\pm0.005$ & 6.5 & $6\times10^{-6}$\\
\end{tabular}
\end{ruledtabular}
\end{table}

The measured gain is concentrated at small pericenters. Across the three families, the mean energy gain per passage, $g(x)$, lies between $0.55$ and $0.68$ in the bin $0<x<0.25$, peaks at $1.10$ to $1.24$ in the bin $0.25<x<0.5$, falls to between $0.11$ and $0.22$ near $x=0.9$, and stays below $0.06$ beyond $x=1.5$. The standard prescription of the Letter instead assigns the same mean gain, $g=\xi$, to every passage with $x<K$, where $\xi=0.5$ and the loss-cone size is $K=3$. The integral of this gain, $\int g\,dx=\xi K=1.5$, is $1.9$ to $2.5$ times the measured single-passage integrals of Table~\ref{tab:threebody}.

The standard prescription transfers more energy per passage because we match it to a hardening rate found by following particles until they escape, not to a single passage. A particle captured by the binary returns and, on average, gains further energy in later passages. To measure this further gain, we also define an encounter, which ends only when the particle moves outward beyond $6.5a$, whether or not it is then unbound. An encounter therefore includes all the passages that a captured particle makes before it first moves beyond $6.5a$. With this definition, $4\times10^5$ parabolic orbits yield $\int g\,dx=1.012\pm0.004$ and a dimensionless hardening rate of $H=10.1$, compared with $H=6.0$ for a single passage (Table~\ref{tab:threebody}). About $40\%$ of these particles are still bound to the binary when their encounter ends, however, and their later passages are left out. Reference~\cite{Quinlan1996} instead followed initially unbound particles until they escaped. For a circular equal-mass binary in the hard limit, it found a hardening rate of $17.97$ for particles of a single speed, which corresponds to $H=17.97\sqrt{2/\pi}\simeq14.3$ in a Maxwellian background. It quotes $H\simeq16$ as typical of hard binaries. We choose $\xi K=1.5$, which gives $H=15$, between these two values, and we use the same $H$ for the core supply of the Letter.

\section{S3.
Monte Carlo method}
The Monte Carlo calculation tests Eq.~(2) of the Letter directly by following the spike particles around the binary as the binary depletes the spike and self-interactions replenish it. The particles have equal masses and move on Keplerian orbits about a point mass $M_{\rm B}$. The calculation is orbit-averaged, which means that we represent each particle by the energy and angular momentum of its orbit and draw a position along the orbit only when one is needed. We follow only the particles on orbits whose apocenter, the largest radius that the orbit reaches, lies below $r_{\rm out}$, and we set $r_{\rm out}=r_{\rm sp}$ unless stated otherwise. These orbits form the simulated region, which is thus a set of orbits and not a volume of space. Particles on orbits that reach beyond $r_{\rm out}$ belong to a time-independent reservoir.

We draw $2\times10^5$ initial points from the isotropic Eddington distribution of the ACD spike, the distribution function that reproduces its density profile in the Keplerian potential of $M_{\rm B}$. The reservoir needs points on orbits that reach beyond $r_{\rm sp}$, but an isotropic distribution places particles on such orbits only if the density falls with radius there. We therefore replace the constant core density beyond $r_{\rm sp}$ by a power law that falls outward from $\rho_0$, with $\rho\propto r^{-3/4}$ in the massive-mediator models and $\rho\propto r^{-(3+n)/4}$ in the power-law models. Each point has a velocity and a radius between $0.01$~pc and $r_{\rm out}$. The mass between these radii is divided equally among the points, which gives $18\Msun$ per point in the benchmark. Points on orbits with apocenters below $r_{\rm out}$ become simulated particles, which number between $2.7\times10^4$ and $1.1\times10^5$ depending on the model. The remaining points, which the Letter calls reservoir particles, form the reservoir. They lie inside $r_{\rm out}$ but on orbits that reach beyond it, and the reservoir therefore samples the part of the undepleted ACD profile that belongs to such orbits. It stays at this profile because its points keep their initial radii and velocities for the whole run. The reservoir points serve as scattering partners for the simulated particles and as the source of the particles that scattering brings into the simulated region.

The calculation advances in time steps $\Delta T$, whose length we specify at the end of this section. At the start of each time step, we place every simulated particle at a position drawn along its orbit with probability proportional to the time spent there, which also sets its velocity. These particles and the reservoir points, which all have the same mass, form the set of possible scattering partners. We sort them into $60$ logarithmic radial bins between $10^{-4}$~pc and $r_{\rm out}$ and take the density $\rho$ of each bin to be the mass of its members divided by the volume of its shell. For each simulated particle, we then divide the time step into up to $256$ substeps, each of which contains one scattering trial.

In a trial of a simulated particle, we place the particle at a new position drawn along its orbit in the same way and draw a partner at random from the radial bin that contains this position. The partner keeps the velocity that it had at the start of the time step. To obtain the relative speed $v_{\rm rel}$ of the pair, we combine the radial and tangential velocities of the two particles, drawing the direction of each tangential velocity at random around the radial direction. The pair scatters in a substep of length $\Delta t$ with probability $1-\exp(-p)$, where $p=\rho\,(\sigma/m)\,v_{\rm rel}\Delta t$ is the expected number of scattering events and $\rho$ is the density in their radial bin. If the pair scatters, we draw the new direction of the relative velocity isotropically and give the particle its new velocity, which fixes its new orbit. We leave the partner unchanged because it has its own trials, and updating both members of a pair would count each scattering event twice. Each particle therefore scatters at the correct rate, and scattering among simulated particles conserves energy and momentum on average rather than pair by pair.

We evaluate $\sigma$ at the relative speed $v_{\rm rel}$ of each pair. Because $v_{\rm rel}$ is on average larger than the local one-dimensional velocity dispersion that enters $t_r$, self-scattering in the Monte Carlo calculation is less effective than $t_r$ suggests wherever $\sigma$ falls with speed (Sec.~S1). Section~S4 tests how much this choice changes the hardening. In every model, we use isotropic scattering and treat $\sigma$ as the momentum-transfer cross section, which weights each scattering event by $1-\cos\theta$, the fraction of the forward momentum that a deflection by the angle $\theta$ removes in the center-of-mass frame. For isotropic scattering, this cross section equals the total cross section, which sets the rate of scattering events. We adopt this effective treatment rather than a forward-peaked alternative for the reason given in Sec.~S4.

We choose the number of substeps separately for each simulated particle so that an estimate of its scattering probability per substep stays below about $0.2$. For this estimate, we draw a position along the orbit at the start of the time step and take the speed $v$ of the particle and the bin density $\rho$ at this position. The estimate uses the larger of the two rates $\rho\,(\sigma/m)\,v_{\rm rel}$ evaluated at relative speeds $v$ and $2v$. For $n\ge2$, and at speeds above $v_t$ in the massive-mediator models, the scattering rate rises as the relative speed falls, and the scattering probability of pairs with relative speeds below $v$ can still exceed this bound. Because a particle scatters at most once per substep, such pairs then scatter less often than their rate requires. This reduction occurs at low relative speed, where a scattering event transfers little momentum, and it matters less than the choice of the speed at which $\sigma$ is evaluated. If the estimate calls for more than $256$ substeps, we use $256$ and accept a larger probability per substep. Raising this limit to $1024$ changes the shrinkage of the binary in Table~\ref{tab:conv} by less than $0.4\%$.

Once per time step, we draw a partner at random for each reservoir point from its radial bin, and the pair scatters with probability $1-\exp(-p)$, where $p$ now uses the full time step $\Delta T$ in place of $\Delta t$. If the pair scatters and the new velocity corresponds to a bound orbit with apocenter below $r_{\rm out}$, we inject a new simulated particle, a scattered copy of the reservoir point, on that orbit. The reservoir point itself keeps its radius and velocity in every case, and the reservoir is therefore never depleted, however many particles it injects. Conversely, a simulated particle that is scattered onto an unbound orbit or onto an orbit with apocenter above $r_{\rm out}$ leaves the simulated region, and we delete it without adding it to the reservoir.
Like the simulated particles, the reservoir points scatter isotropically in every model. We make this choice because the reservoir points never change, and Sec.~S4 shows that forward-peaked scattering then fails in our implementation.

In each substep, a simulated particle first makes its passages through the loss cone and then has its scattering trial. A particle whose pericenter lies inside the loss cone, $r_p<Ka$, makes one passage per orbital period $P$. If $P$ is longer than the substep $\Delta t$, the particle makes a passage in the substep with probability $\Delta t/P$. If $P$ is shorter, the particle makes passages one after another, each on the orbit that the previous passage gave it, until their periods add up to $\Delta t$ or its pericenter leaves the loss cone. Each passage changes the energy and the angular momentum of the particle according to the standard or the measured prescription. Under the standard prescription, it raises the energy per unit mass by $\Delta E$, drawn from an exponential distribution of mean $\xi G\mu/a$. To set the new angular momentum, we place the particle at the radius $\max(a,r_p)$ with the speed that corresponds to its new energy and draw the direction of its velocity isotropically. If the particle cannot reach this radius with its new energy, we instead place it at $0.999$ times the largest radius that this energy allows.

Under the measured prescription, we instead draw at random one of the three-body passages of Sec.~S2, taken from the ensembles of $4\times10^5$ orbits per family. We use the parabolic family for orbits with semi-major axis $s>50a$, the $s=20a$ family for $10a<s\le50a$, and the $s=5a$ family for $s\le10a$. We sort the passages of each family into bins of width $0.25$ in $x=r_p/a$ and draw from the bin that contains the value of $x$ of the particle. The sampled passage sets $\Delta E$ and the outgoing angular momentum jointly. For the angular momentum, we assign the outgoing pericenter $r_{p,\rm out}/a$ of the sampled passage to the particle at its updated energy. A bound orbit cannot have a pericenter larger than its semi-major axis. If the particle stays bound, we therefore limit the assigned pericenter to at most $0.999$ times the semi-major axis at this energy so that every outgoing pair $(E,L)$ of energy and angular momentum corresponds to a possible orbit.

A passage can also move a particle out of the simulated region, onto an unbound orbit or onto an orbit with apocenter above $r_{\rm out}$. Such a particle counts as ejected, even if it stays bound to the binary, whereas a particle that leaves after a scattering event does not. In every time step, the binary loses the energy that the simulated particles gain in their passages.

We add the core supply as an analytic term, without particles. In each time step, a core mass $\dot M_{\rm core}\Delta T$ passes through the loss cone, where $\dot M_{\rm core}$ is the full-loss-cone rate of Eq.~(4) of the Letter, and the binary loses an energy $\xi G\mu/a$ per unit of this mass. The core supply does not overlap the simulated region, because it counts particles that fall into the loss cone from beyond $r_{\rm sp}$, whereas simulated orbits have apocenters below $r_{\rm out}=r_{\rm sp}$. Some reservoir points are on orbits with $r_p<Ka$, but they make no passages in the calculation, because the core supply already represents the loss-cone orbits that reach beyond $r_{\rm sp}$. In the test of Sec.~S4 that sets $r_{\rm out}=2r_{\rm sp}$, however, orbits with apocenters between $r_{\rm sp}$ and $2r_{\rm sp}$ are counted twice, and this double counting accelerates the hardening.

After the binary has lost energy to the dark matter (DM) in a time step, we evolve its separation and eccentricity under GW emission~\cite{Peters1964} in $20$ substeps. The time step $\Delta T$ is the smallest of $1$~Myr, $0.02$ times the GW inspiral time, and $0.01$ times the hardening time due to the DM. For the GW inspiral time at eccentricity $e$, we use the merger time of a circular binary with the same masses and separation~\cite{Peters1964}, multiplied by $(1-e^2)^{7/2}$.

\section{S4.
Validation}
Claude (Anthropic) and Codex (OpenAI) wrote the codes used in this work under our direction (see the AI Use Disclosure of the Letter). We validate the Monte Carlo calculation with four tests.
First, we run the seven models without a binary to test how well the simulated spike keeps the ACD profile. Between $1$~Myr and $1$~Gyr, scattering off the time-independent reservoir changes the simulated mass by factors that range over the models from $1.0$ to $5.8$ inside $1$~pc, $0.6$ to $4.2$ inside $10$~pc, $0.5$ to $4.6$ inside $30$~pc, and $0.5$ to $5.3$ inside $100$~pc. This drift shows that the ACD profile is not an exact steady state of our scattering operator. The ACD profile is the steady state of a heat-conducting fluid that has an absorbing inner boundary and a cross section set by the local velocity dispersion~\cite{ShapiroParaschalidis2014}. We instead follow individual scattering events and evaluate $\sigma$ at the relative speed of each pair, and nothing absorbs particles at the center in a run without a binary. The missing absorber changes the drift only within a few parsecs of the center. The simulated mass inside $1$~pc grows in six of the seven models. Because this growth occurs where the missing absorber matters, it does not by itself show that the simulated spike supplies the loss cone faster than the ACD equilibrium spike would.

The drift is slow and remains small compared with the depletion by the binary. In the first $2$~Myr, the simulated mass inside $30$~pc changes by less than $2\%$ without a binary, but the binary removes more than $98\%$ of it in every model. After $1$~Gyr with the binary and the core supply, this region holds at most $6.3\%$ of its initial mass and less than $2\%$ of the mass that it holds without a binary.

Second, we check the shell sum of the Letter against the full-loss-cone flux of the simulated particles. To measure this flux, we hold the benchmark binary at a fixed separation $a$, keep the simulated particles on their initial orbits, and count their loss-cone passages without ejecting any particle. When we draw the simulated particles only at radii $r\ge a$, the range that the shell sum of the Letter covers, the fluxes are $2.54\times10^6$ and $6.00\times10^6\Msun$\,Myr$^{-1}$ at $a=10$ and $1$~pc, compared with shell estimates of $3.70\times10^6$ and $6.11\times10^6\Msun$\,Myr$^{-1}$. The simulated flux lies $31\%$ below the shell estimate at $a=10$~pc and $2\%$ below it at $a=1$~pc ($3.5\%$ below it in the mean over random draws, each of which has a sampling error of $3\%$). The two differ mainly because the shell sum counts all the mass between $a$ and $r_{\rm sp}$, including particles on orbits that reach beyond $r_{\rm out}$. These particles account for $46\%$ of the sum at $a=10$~pc but only $5\%$ at $a=1$~pc. The simulation assigns them to the reservoir and leaves their passages to the core supply (Sec.~S3). The simulated flux falls short by less than their share, because the shell sum assigns to each particle the period of a circular orbit at its current radius, and most simulated particles return sooner. The shell sum thus underestimates the flux of the simulated particles, but it overestimates that of the reservoir orbits by nearly the same amount. When we add the full-loss-cone flux of the reservoir orbits to the simulated flux, the total agrees with the shell estimate to within $2\%$ at both separations. The shell sum of the Letter therefore does not underestimate the total full-loss-cone flux of the particles that it covers.

The Letter also extends the shell sum to orbits inside $a$. To check this extension at $a=10$~pc, we draw the simulated particles between its inner limit of $0.01$~pc and $r_{\rm out}$, here from $10^5$ instead of $2\times10^5$ points. They yield a flux of $3.8\times10^7\Msun$\,Myr$^{-1}$, most of which comes from orbits inside $a$, compared with a shell estimate of $3.6\times10^7\Msun$\,Myr$^{-1}$ for the same range of radii. This single draw has a sampling error of about $40\%$, because $12$ particles inside $0.1$~pc carry more than half of the flux. Averaged over random draws, the simulated flux is $3.4\times10^7\Msun$\,Myr$^{-1}$, which is $5\%$ below the shell estimate.

Third, to test our integration of the GW inspiral, we evolve the circular benchmark binary from $0.1$~pc under GW emission alone. It merges after $1.0770$~Myr, within $0.05\%$ of the $1.0765$~Myr that the Peters formula gives~\cite{Peters1964}.

Fourth, we test how strongly the benchmark run with the core supply depends on its numerical settings. The separation at $3$~Gyr changes by less than $2\times10^{-4}$~pc when we double the number of initial points, halve the maximum time step, or change the random seed. It decreases by $0.8\%$ when we shift $r_{\rm out}$ to $2r_{\rm sp}$, a test in which some orbits are counted twice (Sec.~S3).

As an independent check, one of us (J.-G.K.) repeated the benchmark calculation with a separate orbit-averaged Monte Carlo code, available at \url{https://github.com/jeonggyukim/henon-mc}. In that calculation, the binary reaches $9.97$~pc at $3$~Gyr with the spike as the only DM supply and $5.91$~pc with the core supply, the same values as in the runs above.

Two physical choices change the benchmark separation at $3$~Gyr more than these numerical settings do. The first is the loss-cone size $K$, a parameter of the standard prescription that sets the normalization of the core supply. At $\xi=0.5$, the separation decreases from $6.91$~pc for $K=2$ to $5.91$~pc for $K=3$ and $4.52$~pc for $K=5$. The second is the speed at which $\sigma$ is evaluated. When the Monte Carlo calculation evaluates $\sigma$ at the local one-dimensional velocity dispersion $v(r)$, as in $t_r$, rather than at the relative speed of each pair, scattering injects mass into the simulated region about $7$ times faster in the benchmark. With the spike as the only DM supply, the binary then shrinks within $1$~Gyr by $0.097$~pc instead of $0.013$~pc in the benchmark and by $0.143$~pc instead of $0.038$~pc for $n=4$, in both cases still less than $1.5\%$ of its initial separation. With the core supply, the benchmark separation at $3$~Gyr is $5.80$~pc instead of $5.91$~pc.

When a light particle mediates the interaction, as in the Coulomb-like $n=4$ model~\cite{ACD2024}, most deflections are small. We therefore also test a forward-peaked scattering operator as an alternative to isotropic scattering. In every trial, this operator deflects the relative velocity of the pair by an angle $\theta$. We draw $1-\cos\theta$ from an exponential distribution with mean $\rho\,(\sigma/m)\,v_{\rm rel}\Delta t$, where $\Delta t$ is the time that the trial covers, and limit the drawn value to its maximum of $2$. If the mean exceeds $0.5$, we scatter the pair isotropically instead. Defined in this way, the operator has nearly the same momentum-transfer rate as isotropic scattering.

In our implementation, the forward-peaked operator fails when the reservoir is a set of points that never changes. At each time step $\Delta T$, it deflects a reservoir point slightly, but the point does not keep the deflection, and successive deflections do not add up. The typical deflection angle grows with the length of the step as $\Delta T^{1/2}$, and the mass that one step injects into the simulated region scales in the same way. The injection rate, which is this mass divided by $\Delta T$, therefore does not converge but grows as $\Delta T^{-1/2}$ when the time step is reduced. It does not help to scatter the reservoir points isotropically and apply the forward-peaked operator only to the simulated particles, because the two operators then do not balance. In a run of the $n=4$ model without a binary, small deflections at first move particles out of the simulated region five to six times faster than isotropic scattering brings them in. The simulated spike loses $80\%$ of its mass within $1$~Gyr, whereas its mass grows by $13\%$ when all scattering is isotropic. In all models, we therefore use isotropic scattering with the momentum-transfer cross section as an effective treatment.

In the fourth test above, the core supply drives nearly all of the hardening and would hide an error in the supply from the spike. We therefore test the convergence again with the spike as the only DM supply (spike-only runs). The runs that give the results of the Letter (production runs) use $\Delta T\le1$~Myr, up to $256$ substeps, and $2\times10^5$ initial points, and we change one of these settings at a time in the $n=3$ and $n=4$ models and only the time step in the benchmark. Table~\ref{tab:conv} lists the shrinkage $\Delta a$ of the binary, the mean rate $\dot M_{\rm inj}$ at which scattering injects mass from the reservoir into the simulated region, and the mean rate $\dot M_{\rm ej}$ at which the binary ejects mass. The time step makes the largest difference. Reducing $\Delta T$ to $0.25$~Myr increases the shrinkage at $3$~Gyr by $1.5\%$ for $n=3$ and $7\%$ for $n=4$, whereas the benchmark separation of $9.97$~pc at $3$~Gyr changes by less than $10^{-4}$~pc. The benchmark and $n=3$ runs have thus nearly converged, but the $n=4$ shrinkage still rises as the time step falls.

The $n=4$ runs depend on the time step because a reservoir point scatters at most once per time step. If the time step is long, pairs with low relative speed, for which $\sigma\propto v^{-4}$ is large, scatter too rarely, and too little mass enters the simulated region. Accordingly, reducing $\Delta T$ to $0.25$~Myr raises the $n=4$ injection and ejection rates by $17\%$ and $10\%$. In the limit $\Delta T\to0$, which we evaluate for the initial state of the $n=4$ model, the injection rate is $46\%$ higher than with $\Delta T=1$~Myr. Even if the shrinkage rose in the same proportion, the $n=4$ binary would shrink by only about $0.12$~pc in $3$~Gyr from its initial separation of $10$~pc. The shrinkage is also small in the other models. In spike-only runs of all seven models with the production settings, the binary shrinks by at most $0.19$~pc in $3$~Gyr, in the model with $v_t=500$~km\,s$^{-1}$ and $\sigma_0/m=2.5$~cm$^2$\,g$^{-1}$.

\begin{table*}
\caption{Convergence of the spike-only runs of the $n=3$ and $n=4$ models, which start at $a_0=10$~pc. We list the shrinkage $\Delta a=a_0-a$ at $3$~Gyr and the mean injection rate $\dot M_{\rm inj}$ and ejection rate $\dot M_{\rm ej}$ between $0.1$ and $3$~Gyr. For each model, the first row uses the production settings, and each further row changes one of them.}
\label{tab:conv}
\begin{ruledtabular}
{\footnotesize\begin{tabular}{llccc}
Model & Variation & $\Delta a$ [pc] & $\dot M_{\rm inj}$ [$\Msun\,$Myr$^{-1}$] & $\dot M_{\rm ej}$ [$\Msun\,$Myr$^{-1}$]\\
\hline
$n=3$, $200$ & production & 0.0405 & $1.00\times10^4$ & $6.0\times10^3$\\
 & $\Delta T\le0.5$~Myr & 0.0410 & $1.02\times10^4$ & $6.1\times10^3$\\
 & $\Delta T\le0.25$~Myr & 0.0411 & $1.03\times10^4$ & $6.2\times10^3$\\
 & $1024$ substeps & 0.0406 & $1.00\times10^4$ & $6.1\times10^3$\\
 & $4\times10^5$ points & 0.0405 & $1.00\times10^4$ & $6.0\times10^3$\\
$n=4$, $500$ & production & 0.0820 & $2.44\times10^4$ & $1.17\times10^4$\\
 & $\Delta T\le0.5$~Myr & 0.0852 & $2.67\times10^4$ & $1.23\times10^4$\\
 & $\Delta T\le0.25$~Myr & 0.0880 & $2.86\times10^4$ & $1.28\times10^4$\\
 & $1024$ substeps & 0.0822 & $2.45\times10^4$ & $1.17\times10^4$\\
 & $4\times10^5$ points & 0.0811 & $2.42\times10^4$ & $1.16\times10^4$\\
\end{tabular}}
\end{ruledtabular}
\end{table*}

\section{S5.
Measured prescription}
The measured prescription serves as a check on the standard one.
It replaces the exponential distribution of energy gains and the isotropic redrawing of the angular momentum with passages sampled from the three-body experiments of Sec.~S2, and each sampled passage sets the energy change and the outgoing pericenter jointly.
Because the sampled passages include energy losses, a particle can be captured onto a more tightly bound orbit and return for further passages.
We can map a sampled passage only approximately onto the simulated particle, because the passage comes from one of only three orbital families and we apply its outgoing pericenter at the particle's own updated energy (Sec.~S3).
For this prescription, we increase the loss-cone size to $K=4$, which covers all pericenters of the three-body experiments and beyond which $g$ is negligible.
Table~\ref{tab:ktab} compares the two prescriptions at $t=1$~Gyr.

With the $H=15$ core supply included, the two prescriptions give separations that agree to within $0.14\%$ for circular and eccentric binaries.
They agree because the measured prescription applies only to the simulated particles, whereas nearly all of the hardening comes from the core supply, which has the same $H$ under both prescriptions (core column of Table~\ref{tab:ktab}). A difference appears when the spike is the only DM supply. The benchmark binary then shrinks by $0.016$~pc under the measured prescription instead of $0.013$~pc under the standard one, and the $n=4$ binary by $0.047$~pc instead of $0.038$~pc. The measured prescription shrinks the binary more, although its mean energy gain per passage is smaller, because the particles return for many more passages. Under the measured prescription, $97\%$ of the passages leave the particle in the simulated region, compared with about $30\%$ under the standard one, and an ejected particle has made about $20$ passages on average instead of about $1.5$. The two prescriptions eject the same number of particles to within $5\%$, but under the measured one an ejected particle has taken on average $1.3$ times as much energy from the binary. To test this explanation, we remove each particle after its first passage. The shrinkage under the measured prescription then falls to $0.005$~pc for the benchmark and $0.013$~pc for $n=4$, which is less than under the standard prescription.

The spike-only runs also support two statements of the Letter. First, a particle takes only limited energy from the binary before it is ejected, even if it returns many times. For the benchmark, the total gain per unit mass before ejection, averaged over the first Gyr, is $0.9\,G\mu/a_0$ under the measured prescription and $0.7\,G\mu/a_0$ under the standard one. These averages include the start of the run, when the binary clears the most tightly bound orbits. After the first Myr, the mean total gain is $0.6$ to $0.7\,G\mu/a$ in the spike-only runs of all seven models under the standard prescription and $0.7$ to $0.8\,G\mu/a$ in the two runs under the measured one, within the range given in the Letter. Second, the hardening time satisfies the lower limit of Eq.~(2) of the Letter, which holds in steady state. After the first $3$~Myr, in which the binary clears most of its loss cone, the spike hardens the binary at a rate $d\ln(1/a)/dt$ below $4\times10^{-5}$~Myr$^{-1}$ in the four spike-only runs of Table~\ref{tab:ktab}. Under both prescriptions, the hardening time is therefore longer than $2.5\times10^4$~Myr, which is the lower limit for the benchmark model and exceeds the limit of $9.2\times10^3$~Myr for the $n=4$ model (Table~\ref{tab:models}).

For the core supply, we adopt $H=15$, which is higher than the value that we measure for particles arriving from the core. Such particles move on nearly parabolic orbits, and parabolic orbits followed until each particle moves beyond $6.5a$ give $H=10.1$ (Sec.~S2). A core supply with this lower value, which corresponds to $\xi=0.5$ and a loss-cone size of $K=2.02$ in Eq.~(4) of the Letter, leaves the benchmark binary at $8.67$~pc after $1$~Gyr instead of $8.09$~pc. The adopted value $H=15$ therefore accelerates the hardening when ejected particles are removed, as they are in the Monte Carlo calculation.
Section~S6 treats their return.

Under the measured prescription, as under the standard one, the binary keeps the inner spike depleted, although some particles lose energy during a passage and are captured onto more tightly bound orbits. In spike-only runs, these particles raise the simulated mass inside $30$~pc to about ten times its value under the standard prescription. At $1$~Gyr, this mass is nevertheless only $4\times10^3\Msun$ for the benchmark model and $9\times10^3\Msun$ for the $n=4$ model, or $2\%$ and $1\%$ of the initial simulated mass inside $30$~pc, and in both cases it lies below $2\times10^{-6}M_{\rm B}$. The Letter gives $2\%$ for the benchmark even under the standard prescription, because its run includes the core supply, which shrinks the binary and its loss cone.

The two approximations in the mapping of a sampled passage onto the simulated particle hardly change the shrinkage of the binary. The first is that we apply the outgoing pericenter of the passage at the updated energy of the particle. In the five runs with the measured prescription in Table~\ref{tab:ktab}, this pericenter would exceed the semi-major axis at the updated energy in $1.0\%$ to $1.2\%$ of the sampled passages that leave the particle bound, and we then limit it to just below this semi-major axis (Sec.~S3). Although rare, these passages account for $10\%$ to $16\%$ of the summed $|\Delta E|$ of all passages that leave the particle bound. In the two spike-only runs, however, the net energy that they give to the particles is only $2\%$ to $5\%$ of the energy that the binary loses. When we redraw the outgoing pericenter at fixed $\Delta E$ instead of limiting it, the separations at $1$~Gyr in these two runs change by less than $10^{-4}$~pc. The second approximation is that we choose among only three orbital families. Moving the boundary between the $s=5a$ and $s=20a$ families from $10a$ to $3a$ changes the shrinkage of the benchmark binary in the spike-only run by $2\%$.

\begin{table}
\caption{Binary separation $a$ at $t=1$~Gyr for runs starting at $a_0=10$~pc, under the standard prescription ($a_{\rm exp}$), which draws the energy gain from an exponential distribution, and under the measured prescription ($a_{\rm tab}$), which samples tabulated three-body passages.
In the run column, $e_0=0$ denotes an initially circular binary and $e=0.9$ a binary held at this eccentricity. The core column lists the dimensionless hardening rate $H$ of the core supply. We performed the $H=10.1$ run only with the measured prescription, and its $a_{\rm exp}$ entry is therefore empty.}
\label{tab:ktab}
\begin{ruledtabular}
{\footnotesize\begin{tabular}{lccc}
Run & core & $a_{\rm exp}$ [pc] & $a_{\rm tab}$ [pc]\\
\hline
benchmark, $e_0=0$ & $H=15$ & 8.092 & 8.090\\
benchmark, $e_0=0$ & $H=10.1$ & & 8.672\\
benchmark, spike only & none & 9.987 & 9.984\\
$n=4$, $500$, spike only & none & 9.962 & 9.953\\
$v_t{=}300$, $2.5$, $e=0.9$ & $H=15$ & 6.791 & 6.782\\
\end{tabular}}
\end{ruledtabular}
\end{table}

\section{S6.
Returning ejecta}
The Monte Carlo calculation removes every particle ejected by the binary, although most of these particles stay bound to the halo.
A particle that approaches the binary with negligible energy and gains the mean energy per unit mass $\xi G\mu/a$ of the standard prescription leaves with the speed $(2\xi G\mu/a)^{1/2}$, which is $(GM_{\rm B}/4a)^{1/2}$ for $\xi=0.5$ and $q=1$.
This typical ejection speed is $800$~km\,s$^{-1}$ at $a=10$~pc and $2500$~km\,s$^{-1}$ at $1$~pc, and both values lie below the escape speed of $1.1\times10^4$~km\,s$^{-1}$ from the center of the ACD halo.
If the halo is static, most ejected particles therefore return toward the binary and can harden it again.

To measure how much returning particles harden a circular binary, we run a separate, direct calculation. Unlike the Monte Carlo calculation of Sec.~S3, it omits the spike, represents the core supply by particles, integrates their orbits directly, and follows them after the binary ejects them. It advances in global time steps, each of which is the smaller of $5$~Myr and $2\%$ of the time in which GW emission alone would merge the binary. In each global time step, we inject particles at the full-loss-cone rate of Eq.~(4) of the Letter, evaluated with $6a$ in place of $Ka$. The limit of $6a$ includes all passages that exchange appreciable energy with the binary, because particles with pericenters beyond $3a$ account for less than $0.1\%$ of the energy that the binary loses when the injected particles first pass it. The direct calculation therefore does not depend on a choice of the loss-cone size $K$. We inject $40$ particles per Myr, but at least $20$ in each time step, and they share the injected mass equally.

Each particle starts at a distance of $20a$ from the binary and moves inward on an orbit with a pericenter below $6a$. For its speed far from the binary, we sample the flux-weighted Maxwellian distribution, in which the Maxwellian speed distribution of the core is weighted by the rate at which particles of each speed reach pericenters below $6a$, gravitational focusing included. At a given speed, we draw the squared angular momentum uniformly between zero and its value for a pericenter of $6a$, as for particles that arrive from an isotropic background. Inside $20a$, we follow the particle with the restricted three-body integration of Sec.~S2, using a time-step parameter of $\varepsilon=0.02$. In this calculation, a passage ends only when the particle moves outward beyond $20a$, and it therefore includes all the pericenter passages of a particle that the binary captures temporarily. We remove the particles that are still inside $20a$ after $3000\,\Omega^{-1}$, which carry less than $0.5\%$ of the injected mass in every run. The binary loses the energy that the particles gain in their passages, and it also shrinks through GW emission~\cite{Peters1964}.

Outside $20a$, the particle moves in the combined gravitational potential of a point mass $M_{\rm B}$ and the static ACD halo, which here consists only of the isothermal core and the Navarro-Frenk-White profile of Sec.~S1. To test how the return of ejected particles depends on the shape of the halo, we also flatten the potential $\Phi_h(r)$ of the spherical halo by evaluating it at the radius $\tilde r$ in place of $r$, where $\tilde r^2=x^2+y^2/(1-\delta/2)^2+z^2/(1-\delta)^2$ and $x$, $y$, and $z$ are Cartesian coordinates centered on the binary. The flattening $\delta$ is zero for a spherical halo, and a positive $\delta$ makes the potential triaxial, with axis ratios of $1-\delta/2$ and $1-\delta$. We integrate the orbit with the leapfrog scheme of Sec.~S2 and a time step of $0.03\min[r/v,(r/|\ddot{\bf r}|)^{1/2}]$, where $r$ is the distance of the particle from the binary, $v$ is its speed, and $\ddot{\bf r}$ is its acceleration. Along the orbit, the particle scatters at the rate $\rho\,(\sigma/m)(u)\,u$, where $\rho$ is the local halo density and $\sigma/m$ is evaluated at $u=(v^2+3v_0^2)^{1/2}$. This $u$ is the root-mean-square speed of the particle relative to halo particles with the one-dimensional velocity dispersion $v_0$ of the core, a value that we use at all radii. A particle that scatters rejoins the halo population, which the injected flux already counts in full, and we therefore remove it at its first scattering. If the particle instead re-enters the region inside $20a$ with a pericenter below $6a$, we integrate its orbit again with the binary at its current separation.

Table~\ref{tab:ret} lists the results.
When both calculations remove ejected particles, the direct calculation (column ``removed'') gives larger separations than the Monte Carlo calculation of the Letter (column ``Letter''), because the core supply of the Letter uses $H=15$, a value that accelerates the hardening (Sec.~S5). The runs with returning particles must therefore be compared with the column ``removed''. In an exactly spherical halo, an ejected particle that stays bound keeps its angular momentum and returns to the binary with the pericenter that it had when it left. Returning particles then raise the energy that the binary loses to core particles by factors of $1.7$ to $3.3$ over the energy lost on first passages alone, and three binaries reach $1$~pc. The $v_t=300$~km\,s$^{-1}$ binary does so after $8.2$~Gyr and merges after $12.4$~Gyr, and the other two reach $1$~pc after $12.9$ and $13.2$~Gyr.

A flattened potential changes the angular momentum of an ejected particle, which can then miss the binary on its return. At $1\%$ flattening, returning particles raise the energy that the binary loses to core particles by factors of only $1.3$ to $1.9$, and only the $v_t=300$~km\,s$^{-1}$ binary reaches $1$~pc, after $12.6$~Gyr. With a flattening of $3\%$ to $10\%$, these factors are $1.1$ to $1.6$, and no binary reaches $1$~pc within $14$~Gyr. The flattened potential also brings other halo particles onto orbits that reach the binary, but the injection at the full-loss-cone rate already counts them. Whatever the shape of the halo, returning particles make almost no difference within the core age. At $t_{\rm age}=0.1$~Gyr, which ACD take as the DF inspiral time, they have changed the separation by at most about $1\%$ in every run.

We repeat the spherical-halo calculation for a binary whose eccentricity is held at $e=0.9$, as in the Letter. We apply this eccentricity only to the GW emission, and the three-body passages are still integrated for a circular binary.
Six of the seven binaries merge after $2.8$ to $6.3$~Gyr, or $28$ to $63$ times the assumed $t_{\rm age}$.
These times are shorter than the $4.3$ to $7.3$~Gyr of Table~I of the Letter, even though the $H=15$ of the Letter accelerates the hardening, because the runs in that table remove every ejected particle. Flattening the halo delays the mergers. At $10\%$ flattening, a case that we run with $e$ held at $0.9$ only for the benchmark and $v_t=300$~km\,s$^{-1}$ models, the binaries merge after $7.9$ and $4.1$~Gyr instead of $5.5$ and $2.8$~Gyr. The benchmark binary then merges even later than in Table~I of the Letter ($6.9$~Gyr), because the $H=15$ of the Letter hardens it faster than the first and returning passages of the direct calculation do together.

We check the numerical convergence of the direct calculation for the benchmark model in the spherical halo and in the halo flattened by $1\%$. In both halos, the separation at $14$~Gyr changes by less than $0.5\%$ when we halve the time-step parameter $\varepsilon$ used inside $20a$, halve the factor $0.03$ in the time step used outside $20a$, halve the $5$~Myr maximum of the global time step, double the number of injected particles to $80$ per Myr, or change the random seed.

The direct calculation holds the halo static and smooth for $14$~Gyr.
This idealization makes ejected particles more likely to return, because only scattering and the flattening can then keep a bound particle from coming back to the binary.

\begin{table*}
\caption{Effect of returning particles.
Separation $a$ in pc at $14$~Gyr for circular binaries starting at $a_0=10$~pc, from Table~I of the Letter and from the direct calculation with ejected particles removed, returning in a spherical halo, and returning in halos with the potential flattened by $1\%$, $3\%$, and $10\%$.
The last two columns give the merger time $t_{\rm m}$ in Gyr at fixed $e=0.9$ from the Letter and from the spherical-halo calculation.}
\label{tab:ret}
\begin{ruledtabular}
\begin{tabular}{lcccccccc}
Model & Letter & removed & spherical & $1\%$ & $3\%$ & $10\%$ & $t_{\rm m}$, Letter & $t_{\rm m}$, spherical\\
\hline
massive, $v_t{=}500$, $3$ (ACD) & 2.44 & 3.07 & 1.52 & 2.42 & 2.63 & 2.74 & 6.9 & 5.5\\
massive, $v_t{=}300$, $2.5$ & 1.38 & 1.71 & merged & 0.89 & 1.10 & 1.34 & 4.3 & 2.8\\
massive, $v_t{=}500$, $2.5$ & 1.60 & 2.03 & 0.89 & 1.64 & 1.74 & 1.80 & 4.9 & 4.0\\
massive, $v_t{=}500$, $25$ & 6.14 & 7.89 & 6.79 & 7.44 & 7.57 & 7.64 & $>14$ & $>14$\\
$n{=}2$, $45$ & 2.41 & 3.07 & 2.01 & 2.51 & 2.67 & 2.78 & 6.8 & 6.3\\
$n{=}3$, $200$ & 2.61 & 3.30 & 1.64 & 2.48 & 2.77 & 2.93 & 7.3 & 5.7\\
$n{=}4$, $500$ & 2.13 & 2.68 & 0.92 & 1.66 & 1.98 & 2.24 & 6.1 & 4.1\\
\end{tabular}
\end{ruledtabular}
\end{table*}

\section{S7.
Analytic estimates}
The Letter quotes four analytic results, which we derive here. The first is that the hardening time for a power-law spike with a full loss cone is $17$ times the DF hardening time of Ref.~\cite{ACD2024} for $n=2$ and $52$ times for $n=4$. A cross section $\sigma\propto v^{-n}$ produces such a spike, $\rho(r)=\rho(a)(r/a)^{-\gamma}$ with $\gamma=(3+n)/4$ (Sec.~S1). The shell sum of the Letter adds $dM\,R_{\rm lc}/P$ over spherical shells of mass $dM$ between $a$ and $r_{\rm sp}$, where $R_{\rm lc}=\min(1,2Ka/r)$ is the loss-cone fraction for pericenters below $Ka$ and $P=2\pi(r^3/GM_{\rm B})^{1/2}$ is the orbital period. For $a\ll r_{\rm sp}$, this sum gives the full-loss-cone flux $\dot M_{\rm FLC}\simeq2\rho(a)(GM_{\rm B})^{1/2}a^{3/2}I_\gamma(K)$, where $I_\gamma(K)=[(2K)^{3/2-\gamma}-1]/(3/2-\gamma)+(2K)^{3/2-\gamma}/(\gamma-1/2)$ for $\gamma>1/2$ and $2K>1$. The limit $\gamma\to3/2$, the slope for $n=3$, gives $I_\gamma=\ln2K+1$. Inserting this flux into Eq.~(1) of the Letter gives the full-loss-cone hardening rate $t_{\rm FLC}^{-1}=4\xi(G/M_{\rm B})^{1/2}a^{3/2}\rho(a)I_\gamma(K)$, where $t_{\rm FLC}$ is the hardening time $t_h$ for a spike with a full loss cone. Figure~\ref{fig:notation}(e) shows this time for the benchmark at $a=10$~pc.

The DF hardening rate follows from the power that DF removes from the orbit. According to Ref.~\cite{ACD2024}, this power is $P_{\rm DF}=12\pi N_{\rm DF}(GM_{\rm B})^{3/2}a^{1/2}\rho(a/2)$ for a binary with mass ratio $q=1$, summed over the two black holes for a Coulomb logarithm of $3$. The spike density is taken at $a/2$, the distance of each black hole from the center of mass, and $N_{\rm DF}$ is the fraction of DM particles that move more slowly than the black holes, about $0.2$ for SIDM. Dividing this power by the orbital energy $GM_{\rm B}^2/8a$ gives the DF hardening rate $t_{\rm DF}^{-1}=96\pi N_{\rm DF}(G/M_{\rm B})^{1/2}a^{3/2}\rho(a/2)$.
Because $\rho(a/2)=2^\gamma\rho(a)$, both rates scale as $a^{3/2}\rho(a)$, and their ratio, $t_{\rm FLC}/t_{\rm DF}=24\pi N_{\rm DF}2^\gamma/[\xi I_\gamma(K)]$, does not depend on $a$. For $K=3$ and $\xi=0.5$, this ratio is $16.5$, $30.6$, and $51.9$ for $n=2$, $3$, and $4$, the exponents of the power-law models, and it thus increases with the steepness of the spike. In the limit $a\ll r_{\rm sp}$, it falls to $2.7$ for $n=0$, the exponent of the massive-mediator cross section below $v_t$ (Sec.~S1), but the shell sum approaches this limit slowly and still gives $3.3$ at $a=0.1$~pc for an $n=0$ spike with the $r_{\rm sp}$ of the benchmark. The benchmark spike has the shallow $n=0$ slope only at large radii, where $v(r)<v_t$. Its inner part has $\gamma=7/4$, the slope for $n=4$, and the shell sum in Fig.~2(a) of the Letter accordingly gives a ratio of $48$ to $52$, close to the analytic value of $51.9$. In the model with $\sigma_0/m=25$~cm$^2$\,g$^{-1}$, a larger $v_0$ makes the binary hard only below $a_h\simeq3$~pc and ends the spike at $r_{\rm sp}=51$~pc. The limit $a\ll r_{\rm sp}$ then fails at $a=10$~pc, where the ratio reaches $76$, but the binary is not yet hard at this separation.

The second result is that the core supply and GW emission alone reproduce the separations and merger times of the Letter, which one of us (J.-O.G.) also found in an independent calculation. When we omit the spike and keep only the core supply, Eqs.~(1) and (3) of the Letter give $d(1/a)/dt=(HG\rho_0/v_0)(1+Ka/r_{\rm sp})$ with $H=4\pi(2/\pi)^{1/2}\xi K$. We add the GW term of Ref.~\cite{Peters1964} to this rate and integrate from $a_0=10$~pc, with $e=0$ for the separations $a_3$ and $a_{14}$ at $3$ and $14$~Gyr and with $e$ fixed at $0.9$ for the merger time $t_{\rm m}$. The results in Table~\ref{tab:analytic} agree with the Monte Carlo values of Table~I of the Letter to within $4\%$. They are equal to or slightly larger than those values because the Monte Carlo runs also include the spike, which adds a small supply.

The third result is the GW frequency above which GW emission shrinks a circular binary faster than the core supply does. For $Ka\ll r_{\rm sp}$, the core supply and GW emission together give $da/dt=-Sa^2-B/a^3$, where $S=HG\rho_0/v_0$ follows from the rate above and $B=64G^3\mu M_{\rm B}^2/5c^5$, with the speed of light $c$, is the GW term of Ref.~\cite{Peters1964}. The two terms are equal at the separation $a_*=(B/S)^{1/5}$. Because the GW frequency is $f_{\rm GW}=(GM_{\rm B}/a^3)^{1/2}/\pi$ at zero redshift, this separation corresponds to a frequency $f_*$, and GW emission is the faster process above $f_*$. The residence time at each frequency is proportional to $a/|da/dt|$, and its ratio to that of pure GW inspiral is therefore $[1+(f_*/f_{\rm GW})^{10/3}]^{-1}$. For the benchmark, $a_*=1.0$~pc and $f_*=0.05$~nHz. Across the seven models, $f_*$ lies between $0.03$ and $0.06$~nHz, and the ratio at $1$~nHz differs from unity by at most $10^{-4}$. The core supply alone thus produces no turnover at the frequencies that PTAs measure.

The fourth result relates the residence time to the cumulative mass passing through the loss cone. For a circular binary of fixed masses, let $f=f_{\rm GW}$ and $\mathcal R(f)=(dt/d\ln f)/(dt/d\ln f)_{\rm GW}$, where the denominator includes only GW emission. Since $f\propto a^{-3/2}$, Eq.~(1) of the Letter gives
\begin{equation}
\frac{d\ln f}{dt}=\left(\frac{d\ln f}{dt}\right)_{\rm GW}
+\frac{3\xi}{M_{\rm B}}\dot M_{\rm enc}.
\end{equation}
Dividing by the total rate and integrating for constant $\xi$ gives
\begin{equation}
\int_{f_1}^{f_2}[1-\mathcal R(f)]\,d\ln f
=\frac{3\xi}{M_{\rm B}}\int_{t(f_1)}^{t(f_2)}\dot M_{\rm enc}\,dt.
\label{eq:residence}
\end{equation}
The mass integral counts a particle each time it passes through the loss cone.

We ask how much mass must pass through the loss cone to reproduce the DF curve in Fig.~2(c) of the Letter. In the inner $r^{-7/4}$ spike the DF and GW contributions to $d\ln f/dt$ scale as $a^{-1/4}$ and $a^{-4}$, respectively. Their ratio therefore scales as $a^{15/4}\propto f^{-5/2}$. With $\mathcal R\simeq0.80$ at $f_1=2$~nHz, we have $\mathcal R^{-1}-1\simeq0.25(f/f_1)^{-5/2}$. For $f_2=4$~nHz, the left-hand side of Eq.~\eqref{eq:residence} is $(2/5)\ln[1.25/(1+0.25\times2^{-5/2})]\simeq0.072$. For $\xi=0.5$ the required mass is thus $0.048M_{\rm B}\simeq80M_{\rm sp}$. GW emission alone carries the benchmark binary across this source-frame frequency interval in $0.55$~Myr, compared with $t_r(r_{\rm sp})=15$~Myr.

\begin{table}
\caption{Core-only analytic integration compared with the Monte Carlo results of Table~I of the Letter (in parentheses).}
\label{tab:analytic}
\begin{ruledtabular}
{\footnotesize\begin{tabular}{lccc}
Model & $a_{3}$ [pc] & $a_{14}$ [pc] & $t_{\rm m}$ [Gyr]\\
\hline
massive, $v_t{=}500$, $3$ (ACD) & 5.92 (5.91) & 2.46 (2.44) & 6.91 (6.9)\\
massive, $v_t{=}300$, $2.5$ & 4.27 (4.25) & 1.39 (1.38) & 4.33 (4.3)\\
massive, $v_t{=}500$, $2.5$ & 4.74 (4.68) & 1.65 (1.60) & 4.95 (4.9)\\
massive, $v_t{=}500$, $25$ & 8.74 (8.74) & 6.14 (6.14) & 19.3 ($>14$)\\
$n{=}2$, $45$ & 5.92 (5.89) & 2.45 (2.41) & 6.90 (6.8)\\
$n{=}3$, $200$ & 6.14 (6.12) & 2.63 (2.61) & 7.36 (7.3)\\
$n{=}4$, $500$ & 5.52 (5.49) & 2.16 (2.13) & 6.16 (6.1)\\
\end{tabular}}
\end{ruledtabular}
\end{table}